%% file: main.tex
\documentclass[twocolumn,amsmath,authoryear]{aastex702}

\graphicspath{{./}{figures/}}

\usepackage{graphicx} 
\usepackage{amsmath}
\usepackage{mathptmx} 
\usepackage{amssymb}
\usepackage{comment}
\usepackage{booktabs}
\usepackage{import}

\usepackage{placeins}

\newcommand{\rp}{\emph{r-}process}
\newcommand{\sproc}{\emph{s-}process}
\newcommand{\nc}{neutron-capture}

\newcommand{\rf}{\emph{r}-process fraction}

\newcommand{\fe}{\ensuremath{\text{[Fe/H]}}}
\newcommand{\thii}{Th~{\sc ii}}

\newcommand{\frage}{$f_r$--age}
\newcommand{\frfe}{$f_r$--[Fe/H]}
\newcommand{\fxrage}{$f_{\text{X},r}$--age}
\newcommand{\fxrfe}{$f_{\text{X},r}$--[Fe/H]}
\newcommand{\xrfeage}{[X/Fe]$_r$--age}
\newcommand{\xrfefe}{[X/Fe]$_r$--[Fe/H]}
\newcommand{\psage}{$\log\epsilon\text{(Th/X)}_{0,r}$--age}
\newcommand{\psfe}{$\log\epsilon\text{(Th/X)}_{0,r}$--[Fe/H]}

\usepackage{natbib}
\defcitealias{Spina2018}{S18}
\defcitealias{Botelho2019}{B19}
\defcitealias{Bedell2018}{B18}
\defcitealias{Kobayashi2020}{K20}
\defcitealias{Azhari2025}{A25}

\begin{document}

\title{The Evolution of the \textit{r-}process Fraction in the Milky Way Disk}

\author[orcid=0009-0002-6927-5259,gname=Erin,sname='Huntzinger']{Erin Huntzinger}
\affiliation{Department of Physics and Astronomy, University of California Davis, 1 Shields Avenue, Davis, CA 95616, USA}
\email[hide]{eehuntzinger@ucdavis.edu}  
\author[orcid=0000-0002-5463-6800,gname=Erika,sname='Holmbeck']{Erika M.\ Holmbeck} 
\affiliation{Lawrence Livermore National Laboratory, 7000 East Avenue, Livermore, CA 94550, USA}
\email{}
\author[orcid=0000-0001-8818-0795,gname=Stefano,sname='Valenti']{Stefano Valenti}
\affiliation{Department of Physics and Astronomy, University of California Davis, 1 Shields Avenue, Davis, CA 95616, USA}
\email{}  
\input{abstract}

\input{introduction}

\input{stellar-sample}

\input{methods}

\section{Results and Discussion}
\label{sec:discussion}
\input{discussion-total-r-process-fractions}

\input{discussion-elemental-r-process-fractions}

\input{discussion-r-process-abundances}

\input{discussion-pre-stellar-ratio}

\input{summary}

\begin{acknowledgments}
This material is based upon work supported by the U.S.\ Department of Energy, Office of Science, Office of Workforce Development for Teachers and Scientists, Office of Science Graduate Student Research (SCGSR) program. The SCGSR program is administered by the Oak Ridge Institute for Science and Education (ORISE) for the DOE. ORISE is managed by ORAU under contract number DESC0014664. All opinions expressed in this paper are the author’s and do not necessarily reflect the policies and views of DOE, ORAU, or ORISE.
This work was performed under the auspices of the U.S.\ Department of Energy by Lawrence Livermore National Laboratory under Contract DE-AC52-07NA27344.
In addition, the authors would like to thank Alexander P.\ Ji for providing comments on the model and analysis presented in this work.
\end{acknowledgments}

\software{
\texttt{matplotlib} \citep{matplotlib},
\texttt{numpy} \citep{numpy},
\texttt{scipy v1.14.0} \citep{scipy},
\texttt{scipy.odr} \citep{Boggs1990}.
}

\bibliography{bib}{}
\bibliographystyle{aasjournalv7.1}

\input{appendix}

\end{document}

%% file: abstract.tex
\begin{abstract}

The relative enrichment of elements formed by different neutron-capture processes is thought to evolve with time, and the observation of heavy elements in stellar atmospheres made by neutron capture provides insight into the evolution of the Milky Way's chemical composition.
However, it is not clear how many enrichment events have occurred in order to produce the elements we observe today, particularly in the Galactic disk, where stars contain contributions to the abundances of \nc\ elements from several generations of enrichment events and processes.
In this work, we introduce a new method for isolating the fraction of observed stellar \nc\ abundances that were produced by rapid neutron-capture nucleosynthesis (the \rp) in the Milky Way disk by fitting the neutron-capture abundance patterns of stars with a two-component model.
We develop our method on a sample of Solar twins in the Milky Way disk and determine the temporal and \fe\ evolution rates of the \rf, \rp\ abundances, and \rp\ production ratios (X/Th) for 12 \nc\ elements.
We find that the \rp\ contribution to neutron-capture elements decreases over both time and metallicity in the Milky Way disk, suggesting that other neutron-capture processes occur at a higher rate than the \rp. Our method is most robust for the heavier \nc\ elements (Sm, Eu, Gd, Dy) whose production is dominated by the \rp, while \nc\ elements primarily produced by other processes may require a more complex model.
These results set a foundation for direct observational comparison of \rp\ enrichment across metallicities.
\end{abstract}

%% file: introduction.tex
\section{Introduction}

Various nuclear processes are responsible for the production of heavy metals in astrophysical environments, and different production pathways correspondingly reveal different aspects of stellar and galactic formation.
Neutron capture processes are responsible by far for the naturally occurring abundance of elements heavier than iron in the Solar system \citep{Burbidge1957}. Neutron-capture processes are further divided into sub-processes, depending on the relative neutron flux. Slow neutron capture (the ``\emph{s}-process'') is capable of producing elements up to bismuth, while only the intermediate neutron-capture (``\emph{i-}'') process and rapid neutron-capture (``\emph{r-}'') process are thought to produce the actinides {($89 \leq Z \leq 103$)}.
However, while the \emph{i-}process is potentially capable of producing radioactive actinides like thorium and uranium, it is unlikely to contribute significantly to observed actinide abundances \citep{Choplin2022,Choplin2025,Choplin2026}.
As such, the \rp\ is considered to be the dominant source of actinide enrichment in the Solar system, but due to large uncertainties in both the nuclear physics and astrophysics governing the \rp, the production and enrichment pathways of \rp\ elements, particularly actinides, in the Milky Way (MW) remain poorly understood.

As the \rp\ itself cannot be reproduced in a laboratory setting, astrophysical observations are one of the primary sources of data on the \rp\ and its enrichment pathways.
Currently, the coalescence of two neutron stars in a binary system---binary neutron star mergers (NSMs)---are the only observationally confirmed main \rp\ site \citep{Cowperthwaite2017,Drout2017,Kilpatrick2017}.
Magnetar giant flares have recently emerged as the prominent candidate for low-metallicity \rp\ enrichment at early cosmic times, as they have short delay times and relatively high event rates,
although direct secondary confirmation is still needed to conclusively determine their contribution to \rp\ abundances in the Galaxy \citep{Patel2025}.
Other proposed candidate \rp\ sites include various types of supernovae (SNe), {such as magnetohydrodynamic jet-driven (MHD-jet) SNe  \citep{Winteler2012,Nishimura2015,Nishimura2017} or common-envelope jets SNe \citep{Grichener2019}}, which have been favored as \rp\ sites since being proposed in \cite{Burbidge1957}.
Standard core-collapse supernovae (CCSNe) are {no longer considered dominant sources of elements with $Z\gtrsim 56$} \citep{Arcones2013}, but {they are a strong candidate for the production of light \nc\ elements with $Z \lesssim40$ \citep{Wanajo2001,Travaglio2004,Beers2005,Honda2006,Frebel2018}}. 
In contrast to the long delay times of NSMs,  MHD-jet SNe may have sufficiently short delay times to account for chemical enrichment at the earliest cosmic times, but these events also currently lack direct observationally evidence \citep{Cescutti2015,Wehmeyer2015}.

While direct observations of \rp\ events, such as through the ``kilonova'' light curves following NSMs, can provide some insight into the elemental yields of a single \rp\ event, such observations are rare, and, in the case of NSMs, the currently limited inventory of their light curves alone is insufficient to conclusively determine event rates, delay times, and yields.
Instead, observations of stars in the MW are used as an indirect probe to constrain the enrichment history of the \rp.
With a few exceptions, heavy-element abundances derived from a star's photosphere record the conditions in which the star formed, thereby allowing observable elements to be used as tracers of events that chemically enriched the gas prior to the star's birth.
In particular, the elemental abundances in the photospheres of old, ``metal-poor'' ($[\text{Fe/H}]<-1$\footnote{{$[\text{X/Y}] = \log_{10}(N_\text{X}/N_{\text{Y}})_* - \log_{10}(N_\text{X}/N_{\text{Y}})_\odot$, where $N_\text{X}$ is the number density of element X, and ``*'' and ``$\odot$'' refer to these number densities in the star and in the Solar system, respectively.}}) stars hold fossil records of the first {few} enrichment events. Composed of past galactic satellites that the MW has accreted, the halo hosts an abundance of such old, metal-poor stars \citep{Belokurov2018,Hayes2018,Haywood2018,Helmi2018}.
In this manner, the \rp\ abundances of metal-poor stars in the MW halo can be interpreted as tracers of individual or a few consolidated \rp\ events.
Because they hold such pristine records of very few \rp\ events, metal-poor stars have historically been used to constrain \rp\ event yields and rates \citep[e.g.,][]{Battistini2016,Cote2019,Ji2018,Skuladottir2019,Mishenina2022,Ou2024}.
On the other hand, the MW's disk is composed of relatively younger stars, whose photospheres contain a cumulative record of \rp\ events over the history of the MW disk and reflect the overall evolution of \rp\ enrichment in the Galaxy.
{Unlike halo stars, disk stars are concentrated near the Galactic plane (scale height $\lesssim$a few kpc) and are gravitationally bound to the MW in predominantly prograde, nearly circular orbits \citep{Bensby2003,BlandHawthorn2016}.}
{The MW disk is broadly split into a thin and a thick disk. The thin disk has a scale height of $\sim$200--350~pc \citep[e.g.,][]{Bovy2012}, and is comprised of younger stars (age $\lesssim9~$Gyrs) with relatively low vertical velocities \citep[e.g.,][]{Rix2013} that were formed \textit{in-situ} \citep{Haywood2013,Haywood2016}.
The thick-disk component \citep{Yoshii1982, Gilmore1983}, in contrast, extends to scale heights of up to $\sim$1~kpc and is comprised of older stars (age $\gtrsim9~$Gyrs) with higher vertical velocities, that were either born early in the Galaxy's formation and later migrated outward \citep[e.g.,][]{Schonrich2009} or formed elsewhere and later fell into a disk orbit \citep[e.g.,][]{Carollo2010,Carollo2019,An2020}.
Furthermore, the chemistry of the thin and thick-disk populations have also been shown to differ, notably in their $\alpha$ elements \citep{Hawkins2015,Masseron2015}.}

When comprehensively analyzed, the observations of metal-poor stars with various types of chemical enrichment paint a picture of how much different nucleosynthetic pathways contribute to the overall chemical composition of the early Galaxy.
Stars demonstrating an overabundance of heavy \nc\ elements (traced by europium, Eu) relative to iron ($\text{[Eu/Fe]}>+0.3$ and $[\text{Ba/Eu}]<0$) are considered ``\rp\ enhanced'' \citep{Cain2020,Ezzeddine2020}, and their enrichment is attributed to the ``main'' \rp.
However, existing galactic chemical evolution (GCE) models struggle to reproduce the stellar abundances of \nc\ elements in these low-metallicity \rp-enhanced stars.
For example, the existence of very \rp-enriched stars at very low metallicities ($\fe<-2.0$) reveals the need for fast \rp\ enrichment at early cosmic times, and NSMs have delay times that are too long and rates that are too low to account for the enhanced \rp\ abundances that are observed \citep{Argast2004,Cescutti2015,Cote2017}.
Delay times of \rp\ sites and constraints on chemical enrichment events at early times in the Galaxy could be constrained if the ages of metal-poor stars were precisely known. Determining the age of a star in isolation poses a significant challenge, however, and metallicity (\fe) is therefore used as a proxy for age.
Despite this challenge, stellar observations of the specific subset of \rp\ enhanced metal-poor stars with measurable actinide abundances in their spectra are often used in attempts to constrain event rates and yields which cannot be ascertained via direct observation.
When it comes to tracing the \rp\ over time, the actinides are of particular interest as the \rp\ is by far their dominant production mechanism.
By contrast, the lanthanides cannot uniquely owe their production to any single neutron-capture channel process.
As actinides are radioactive elements, measurements of their present day observed abundances has opened the door to using radioactive ``cosmochronometry'' to age-date the \rp\ event(s) that produced them.

The radioactive actinides thorium (Th) and uranium (U) have been detected {so far} in a limited number of metal-poor stars, {with detections of Th in $\lesssim$100 \citep[e.g.,][]{Lin2025,Shah2026,Jeong2026} and U in only eight: BPS CS~31082-001 \citep{Cayrel2001, Hill2002}, BD+17$^\circ$3248 \citep{Cowan2002}, HE~1523--0901 \citep{Frebel2007},
BPS CS~29497-004 \citep{Hill2017},
RAVE~J203843.2--002333 \citep{Placco2017},
2MASS~J09544277+5246414 \citep{Holmbeck2018},
SMSS~J200322.54--114203.3 \citep{Yong2021},
and 2MASS~J22132050--5137385 \citep{Roederer2024}.}
The observed Th and U abundances of metal-poor stars are dominated by their most long-lived isotopes, $^{232}$Th and $^{238}$U, which have half lives of $\sim$14 Gyr and $\sim$4.5 Gyr, respectively.
Utilizing the concept of radioactive decay, it is possible to determine the approximate age of the star if the initial actinide abundance is known.
Solving the equation of radioactive decay of the ratio of an actinide element with a stable, co-produced element, (Act/X), for time, we arrive at the following expression for the time elapsed since the production of these elements:
\begin{equation}
    t \propto \log\epsilon(\text{Act}/\text{X})_0 - \log\epsilon(\text{Act}/\text{X})_*, \label{eqn:radioactivedecay}
\end{equation}
where the ``0'' label refers to the value of the initial ratio, and ``*'' refers to the ratio present in the star as observed today.
The proportionality constant is derived from the actinide isotope's half life.
In metal-poor stars, these initial abundance ratios are thought to reflect the ratio of \rp\ elements that were produced in a given \rp\ event (i.e., the relative \rp\ event yield of two elements), which is known as the \rp\ ``production ratio'' (PR).
These actinide-to-stable PRs are most often taken from theory calculations, as in, e.g., \cite{Cayrel2001,Schatz2002}.
Thorium is most often used for this age-dating process as its absorption features are easier to identify in optical spectra than uranium.
Accurately applying Equation \ref{eqn:radioactivedecay} to stars relies on several non-trivial assumptions, which are not necessarily true and do not apply equally to all stellar populations.

The primary assumption affecting the application of Equation \ref{eqn:radioactivedecay} is that the PR is constant for all stars, which cannot be reliably assumed, especially in the metal-poor regime.
For example, the relative abundances of actinide elements to lanthanide elements (often traced through the Th/Eu ratio) spans $\sim$1 dex across metal-poor stars \cite{Hill2017,Holmbeck2020}---a range that radioactive decay alone cannot account for---strongly indicating variability in \rp\ event yields or production sites at early times.
Although the most metal-poor \rp-enhanced stars should trace between one and a few \rp\ sites, the inability to determine accurate ages or PRs for them prevents their full use in constraining single-\rp\ events and yields.
On the other hand, accurate ages have been determined for some stars: more metal rich stars in the disk.
With known ages, it may be possible to empirically determine \rp\ PRs.
However, being higher-metallicity, these stars likely contain contribution from other production pathways like the \sproc,
which can contribute up to $\gtrsim 90~\%$ of the total abundances of certain \nc\ elements, such as strontium and barium \citep{Simmerer2004,Sneden2008}. Additionally, such stars likely contain contributions from a significant number of enrichment events, and without accurate event yields, the number and type of contributing events cannot be determined.
However, since it is easier to measure ages for stars in the MW disk, a ``multi-event'' \rp\ PR can be derived from disk-star abundances if contributions from other processes are removed.

Significant efforts have been made in recent years to extend the analysis of Th and Eu to the MW disk in attempts to better understand actinide production in the metal-rich regime, with some noting an evolution of the PR over time \citep[e.g.][]{Azhari2025}.
However, applying Equation \ref{eqn:radioactivedecay} to the Th/Eu ratio derived from stellar spectra implicitly requires that the entire Eu abundance is co-produced with Th, i.e., that Eu has pure \rp\ origins.
This assumption likely holds for the most metal-poor, more \rp-enriched stars but not for higher-metallicity stars like the Sun or those found in the MW disk.
It is currently unknown how (or if) the average fractional \rp\ contribution of total observed \nc\ abundances evolves with time and metallicity.

In this work, we demonstrate a new method for isolating the fraction of observed stellar \nc\ abundances that were produced by the \rp\ in the metal-rich regime, setting a foundation for direct observational comparison of \rp\ enrichment across metallicities.
We pioneer our method on a set of Solar-twins in the MW disk \citep{Botelho2019} with known ages and derived \nc-element abundances, including Th.
Our key goal is to determine the stars' \rp\ abundances in order to derive an empirical PR. 
Using the Solar \rp\ pattern as a template, we correct the elemental abundances in the sample for \sproc\ contamination and derive the total \rp\ fraction for each star, as well as the elemental \rp\ fractions and abundances per element per star.
Making use of statistical modeling, we find the temporal evolution of the \rp\ fraction for 12 \nc\ elements in the MW thin disk and corresponding functions for the time-dependent multi-event \rp\ abundance ratios at zero-age Main Sequence (ZAMS) of disk stars.

Section \ref{sec:sample} describes the stellar sample used in our analysis.
We present the empirical method we employ to find the total and elemental \rp\ fractions in Section \ref{sec:methods}.
Our analysis using the prescribed method and the \rp\ fraction results for a sample of Solar twins are presented in Section \ref{sec:methods}. The corrected \rp\ abundances, PRs, and rates relative to age and \fe\ are discussed in Section \ref{sec:discussion}. Section \ref{sec:summary} summarizes the key conclusions of this analysis.

%% file: stellar-sample.tex
\section{Stellar sample}
\label{sec:sample}

Our sample was selected from a set of Solar twins in the MW disk that have been analyzed in {\cite{Bedell2018}, \cite{Spina2018}, and \cite{Botelho2019}, hereafter referred to as \citetalias{Bedell2018}, \citetalias{Spina2018}, and \citetalias{Botelho2019}, respectively}, who initially obtained the sample for use in analyses of rocky planets hosted by Solar twins.
As such, the sample contains stars in both the MW thin and thick-disk populations over a broad range of ages.
These stars were initially selected from the catalog presented in \cite{Ramirez2014a} as part of a Solar-twin planet search, with criteria requiring effective temperature ($T_{\mathrm{eff}}$) within {a standard deviation of} $\pm$100 K of Solar and surface gravity ($\log g$) and \fe\ both within {standard deviations of} $\pm$0.1 dex of Solar.
We selected this sample as it contains high-precision, homogeneously determined abundances of both {actinides and non-actinide \nc\ elements}, as well as isochrone ages spanning a range of $\sim$9 Gyr.
The full sample presented in {\citetalias{Bedell2018} and \citetalias{Spina2018}} contains 79 stars.
Since the goal of our analysis is to determine accurate \rp\ abundances for use in PR studies, we further restrict our selection to stars which have predetermined thorium abundances and isochrone ages---the same choices made by \citetalias{Botelho2019}.
Of the initial 79, these cuts yield 58 stars, not including the Sun, of which 53 are thin-disk and four are thick-disk stars.
{The thin and thick-disk classifications are adopted from \citetalias{Bedell2018} and \citetalias{Botelho2019}, who made the classifications based on age and chemical composition.}
The sample also includes one \sproc\ anomalous thin-disk star, HIP~064150.
We exclude HIP~064150 from the majority of the thin-disk analysis as it is thought to contain contamination from a past binary companion (\citealt{dosSantos2017}, \citetalias{Bedell2018}, \citetalias{Spina2018}), which would interfere with {the} interpretation of {our} results. 
All stars in the sample have kinematic data from Gaia DR2 and/or DR3 \citep{GaiaDR22018,GaiaDR32023}.
{Previous works have identified groupings of metal-poor stars in energy‒action space: the relationship between a star's total orbital energy and its azimuthal action \citep{Binney2010}.
These groupings have been used to indicate populations that have distinct and separate formation histories \citep{Roederer2018,Gudin2021,Shank2023}. We found no such significant groupings in the energy‒action of our sample, supporting their in-situ origin.}

\begin{figure}[t!]
   \centering
   \includegraphics[width=.95\columnwidth]{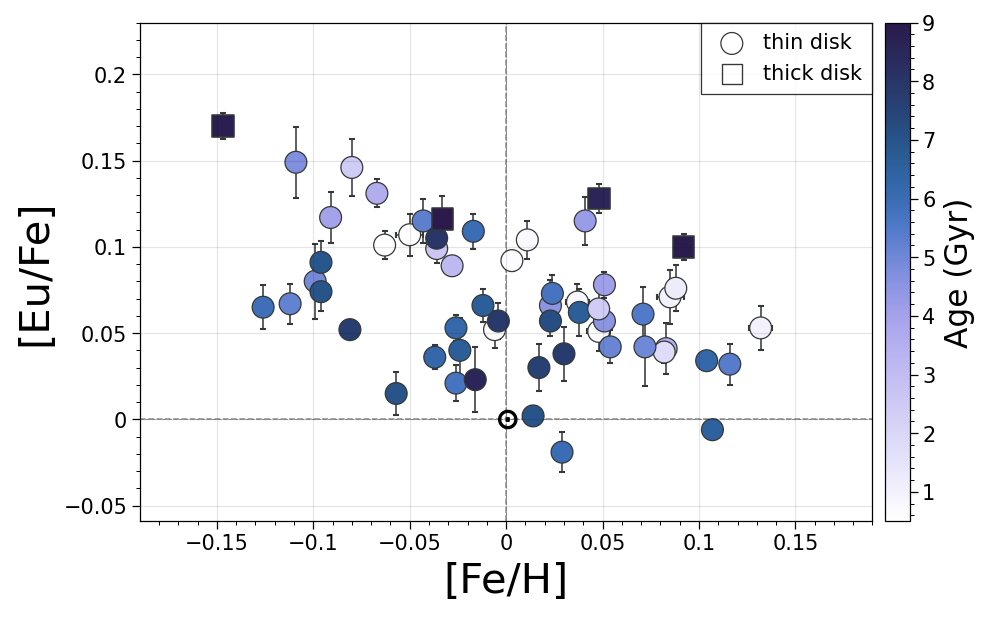}
   \caption{Total [Eu/Fe] versus \fe\ colored by stellar isochrone age for the 57 stars in our sample. Thin-disk stars are represented by circles, and thick-disk stars are represented by squares. The Sun is shown with the ``$\odot$'' symbol {with dashed horizontal and vertical lines indicating the Solar values}.}
   \label{fig:eufe}
\end{figure}

Observations and data reduction have been previously described in \citetalias{Bedell2018}, \citetalias{Spina2018}, and \citetalias{Botelho2019}.
To summarize, all spectroscopic data used in this work were taken with the High Accuracy Radial velocity Planet Searcher (HARPS) echelle spectrograph installed on the 3.6-meter telescope at the European Southern Observatory (ESO), located at La Silla Observatory in Chile \citep{Mayor2003}. The HARPS spectrograph covers a spectral range of $\lambda\lambda$3780--6910\AA\ with resolving power $R=115,000$.
Abundances for 12 neutron-capture elements (Sr, Y, Zr, Ba, La, Ce, Pr, Nd, Sm, Eu, Gd, and Dy) were taken from \citetalias{Spina2018}, who use a differential line-by-line equivalent-width technique to determine stellar parameters and abundances.
Stellar ages were determined {by \citetalias{Spina2018}} via the isochrone method using the \texttt{qoyllur-quipu} code \citep{Ramirez2014b} to calculate age and mass probability distributions from a grid of Yonsei--Yale isochrones \citep{Yi2001,Kim2002}. 
\citetalias{Spina2018} shifted the isochrones by $+0.4$ dex in metallicity [M/H] to account for atomic diffusion at the Solar age \citep{Melendez2012,Dotter2017}, with additional adjustments made to the isochrones' metallicity to account for $\alpha$-enhancement on model atmospheres using Mg abundances from \citetalias{Bedell2018} and Equation 3 of \citet{Salaris1993}.
A complete description of the spectroscopic analysis for the \nc\ elements {(excluding thorium)} and the determination of stellar ages can be found in \citetalias{Spina2018}.
Figure \ref{fig:eufe} shows the [Eu/Fe] and \fe\ abundances for the 57 stars in our sample (HIP~064150 is excluded).
{Being Solar twins, the full \nc\ abundance patterns of our stars agree well with the total Solar abundance pattern. We include these comparisons in Appendix \ref{sec:pattern}.}

The thorium abundances used in this work come from \citetalias{Botelho2019}, who use the same differential abundance method described above to derive thorium abundances from the \thii\ line at 4019\AA. Due to the complex multispecies blend at 4019\AA, spectral synthesis on a star-by-star basis with very high resolution and {signal-to-noise ratio} is required to obtain accurate thorium abundances. \citetalias{Botelho2019} performed spectral synthesis in the $\lambda\lambda$4000--4030\AA\ region using {the \texttt{MOOG} spectral synthesis code} (v2014, \citealt{Sneden1973}), which solves the photospheric radiative transfer with line formation in FGK stars under the local thermodynamic equilibrium approximation.
A full description of the differential analysis and spectral synthesis treatment used for \thii\ 4019\AA\ line can be found in Section 3 of \citetalias{Botelho2019}.

\begin{figure}[t!]
   \centering
   \includegraphics[width=0.9\columnwidth]{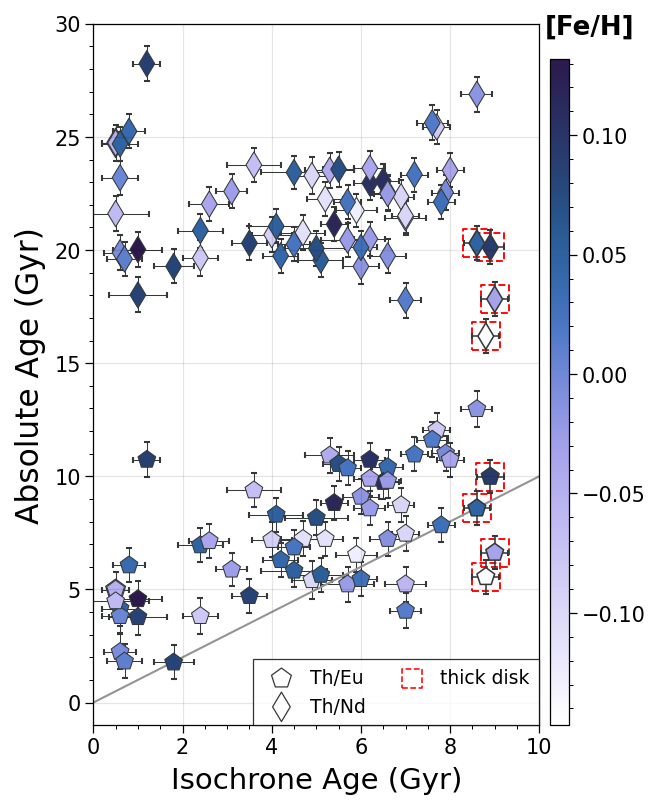}
   \caption{Cosmochronometric ages as calculated from radioactive decay using Equation \ref{eqn:radioactivedecay} with fixed PRs of $\text{Th/Eu}=-0.33$ and $\text{Th/Nd}=-0.91$ compared to the derived isochrone ages. The gray line represents the line along which the absolute and isochrone ages agree. Error bars along the cosmochronometric age reflect the propagated error from the observationally derived Th, Nd, and Eu abundances, while error bars along the isochrone age are from those reported in \citetalias{Botelho2019} and \citetalias{Spina2018}.}
   \label{fig:absage}
\end{figure}

Figure \ref{fig:absage} shows the age determined via the cosmochronometry equation (Equation \ref{eqn:radioactivedecay}) applied to the 57 stars in our sample compared to the isochrone age reported by \citetalias{Spina2018}. We show the cosmochronometry (``absolute'') ages using both the Th/Eu and Th/Nd ratios, with PR values of $-0.33$ dex and $-0.91$ dex, respectively, taken from \cite{Schatz2002}. Not only do the cosmochronometry and isochrone ages not agree, but the ages derived using Th/Nd and Th/Eu also significantly diverge.
This discrepancy arises from the Eu and Nd abundances not being purely co-produced with Th.
The goal of this work is to remove the \sproc\ contribution from the Solar twin abundances such that we are left with a Solar-metallicity equivalent of an \rp-enhanced star from which we can then derive equivalent multi-event \rp\ PRs.

%% file: methods.tex
\section{Methods}
\label{sec:methods}

\subsection{Total \rp\ fractions}
\label{sec:fractions_total}

To accomplish the \sproc\ ``decontamination,'' we first model the total observed neutron-capture abundances of a star as a linear combination of the Solar \rp\ and \sproc\ patterns.
This simple two-component model implicitly assumes (1) that the Solar twins in this sample have no significant \emph{i-}process contamination (which we consider to be a reasonable initial assumption
given that the stars are Solar twins), and (2) that the \sproc\ pattern is constant over this metallicity regime.
We assume the Solar template sufficiently represents the sample given its limited metallicity range ($-0.15\lesssim \text{\fe}_\odot\lesssim0.15$) and that effects on the model due to the metallicity-dependence of the \sproc\ are negligible \citep{Magrini2018}.
{We discuss this assumption and consider a metallicity-dependent \sproc\ pattern in Appendix \ref{sec:discussion/uncertainty}.}
We first fit the 12 neutron-capture elements reported by \citetalias{Spina2018} with this two-component model per star.
We do not include Th in the fit, because we make the approximation that the Th that is measurable in stars is produced solely by the \rp.

First, we consider each star as a linear combination of the Solar \sproc\ and \rp\ patterns. Mathematically, we define our model as a system of linear equations:
\begin{equation}
   \mathbf{A}\vec{x}=\mathbf B,\label{eqn:linear_system}
\end{equation}
where our basis vector $\vec x$ is a 2$\times M$ matrix composed of the Solar \rp\ pattern in first row and the Solar \sproc\ pattern in the second row, and $M$ is the number of elements in our fit (here 12).
In this construction, $\mathbf B$ is the $N$$\times M$ matrix representing $M$ elements observed in our sample of $N$ stars (here 57, plus the one \sproc\ anomalous star).
Lastly, $\mathbf A$ is an $N$$\times 2$ matrix of coefficients expressing how much of each of the two basis patterns constitutes each of the $N$ stars.
We express $\mathbf A$ as:
\begin{equation}
   \mathbf A = \left(\begin{array}{cc}
         x_1 & y_1 \\
         x_2 & y_2 \\
        \vdots & \vdots \\
         x_N & y_N \\
   \end{array}\right),
\end{equation}
where $x_i$ and $y_i$ are the multiplicative factors on the \rp\ and \sproc\ patterns, respectively, for the $i$-th star.
This model sets up a linear system of equations to find the relative \rp\ and \sproc\ contributions in a given star.
To solve this system of equations, we convert the $\log\epsilon$ abundances to linear abundances.
Because we set up the problem as a linear system of equations (Equation \ref{eqn:linear_system}), the stellar abundances should naturally be expressed in linear scale.
Expanding Equation \ref{eqn:linear_system} for one star, we obtain
\begin{equation}
    10^{\log\epsilon(\text X)_*} = x\times10^{\log\epsilon(\text X_r)_\odot} + y\times10^{\log\epsilon(\text X_s)_\odot},\label{eqn:linear_equation}
\end{equation}
where $\log\epsilon(\text X)_*$ is the derived abundance of element X in a star, and $\log\epsilon(\text X_{r,s})_\odot$ are the Solar \rp\ and \sproc\ abundances for element X.
For this analysis, we take the Solar \rp\ and \sproc\ abundances from \cite{Asplund2009}, as is used in \citetalias{Botelho2019} and \citetalias{Spina2018}, with Solar \rp\ and \sproc\ fractions from \cite{Simmerer2004}. We use the fractions from \cite{Simmerer2004} to convert the \cite{Asplund2009} abundances to $\log\epsilon(\text{X}_{r,s})$ form rather than using the quantities for $\log\epsilon(\text{X}_{r,s})$ directly from \cite{Simmerer2004}, as the recorded Solar values vary by source \citep{Asplund2009,Simmerer2004,Sneden2008}. Systematics related to the chosen source for Solar abundances are discussed in Section \ref{sec:discussion/uncertainty}.
We also normalize the abundances to the total Solar pattern, which ensures that high-abundance elements (e.g., Sr) do not dominate the residuals on the minimization routine.
Per star, Equation \ref{eqn:linear_equation} then becomes
\begin{equation}
    10^{[\text{X/H}]_*} = x 10^{[\text{X/H}]_{\odot,r}} + y 10^{[\text{X/H}]_{\odot,s}}.\label{eqn:normalized_equation}
\end{equation}
Here we again use \cite{Asplund2009} for the Solar abundances to maintain consistency with the stellar abundances reported in \citetalias{Botelho2019}.

At this point, standard minimization routines can be used, such as the \texttt{lstsq} routine in the \texttt{linalg} module of the \texttt{scipy} Python library \citep{scipy}.
However, our aim is to minimize the \emph{log} residuals.
Applying \texttt{lstsq} directly to Equation \ref{eqn:normalized_equation} will minimize the \emph{linear} residuals, prioritizing elements with super-Solar abundance.
Instead, we minimize the squared sum of the \emph{log} of the residuals:
\begin{gather}
    R = \sum_\text{X=1}^M \Delta_\text{X}^2, \label{eqn:residual}
   \\
   \Delta_\text{X} = [\text{X/H}]_* - \log_{10}\left[x 10^{[\text{X/H}]_{\odot,r}} + y 10^{[\text{X/H}]_{\odot,s}}\right], \label{eqn:delta}
\end{gather}
where the sum is over all $M=12$ elements in our sample. 
We use the \texttt{minimize} function in the \texttt{scipy.optimize} module to find $x$ and $y$ such that the total residual defined by Equations \ref{eqn:residual} and \ref{eqn:delta} is minimized.
Importantly, we do not impose any particular constraints on $x$ and $y$ other than they must be positive.
Finally, to find the \emph{r} and \sproc\ fractions ($f_{r,s}$, respectively), we normalize by $x + y$.

\subsection{Element-wise \rp\ fractions}
\label{sec:fractions_elemental}

The procedure above obtains an overall best-fit \rp\ fraction for each star in our sample by minimizing the total residuals between the observational elemental abundances and the model fit.
Within our formulation, a true \rp\ fraction per element is defined as
\begin{equation}
     f_{\text{X},r} = \frac{x 10^{[\text{X/H}]_{\odot,r}}}{10^{[\text{X/H}]_*}}. \label{eqn:true-frac}
\end{equation}
If each star were perfectly described by the Solar \emph{r}- and \sproc\ patterns, then $\Delta_{\mathrm{X}}$ would be zero for every element $\mathrm{X}$, and the corresponding fractions would satisfy $f_{\mathrm{X},r}+f_{\mathrm{X},s}=1$.
In practice, these conditions are not always met, since there are star-to-star variations in the elemental abundances.
In this section we will use the residuals to adjust the individual r-process fractions by incorporating them as corrections to $x$ and $y$.
In linear space, we define the element-wise difference as $\delta_\text{X}$:
\begin{equation}
   \delta_\text{X} = 10^{[\text{X/H}]_*} - \left(x 10^{[\text{X/H}]_{\odot,r}} + y 10^{[\text{X/H}]_{\odot,s}}\right). \label{eqn:elemental_delta}
\end{equation}
Note that unlike the $\Delta_\text{X}$ in Equation \ref{eqn:delta}, this $\delta_\text{X}$ is expressed in terms of the linear abundance, and there is no direct conversion between the two.
This new adjustment $\delta_\text{X}$ can be absorbed by the \rp\ component, the \sproc\ component, or both, and we recast this breakdown into
\begin{equation}
   \delta_\text{X} = \delta_{\text{X},r} 10^{[\text{X/H}]_{\odot,r}} + \delta_{\text{X},s} 10^{[\text{X/H}]_{\odot,s}} \label{eqn:elemental_delta_components}
\end{equation}
such that an adjusted version of Equation \ref{eqn:normalized_equation}, in which both the left and right-hand sides are exactly equal (i.e., the observed abundance is exactly reconstructed by the adjusted model), becomes
\begin{equation}
    10^{[\text{X/H}]_*} = (x+\delta_{\text{X},r}) 10^{[\text{X/H}]_{\odot,r}} + (y+\delta_{\text{X},s}) 10^{[\text{X/H}]_{\odot,s}}. \label{eqn:new_model_abd}
\end{equation}
For our fiducial model, we choose $\delta_{\text{X},r}$ and $\delta_{\text{X},s}$ to be scaled proportionally to $x$ and $y$, such that
\begin{equation}
   \frac{\delta_{\text{X},r}}{\delta_{\text{X},s}} = \frac{x}{y}, \label{eqn:delta_frac_coherent}
\end{equation}
yielding
\begin{equation}
   \delta_{\text{X},r} = x \left(\frac{\delta_\text{X}}{x 10^{[\text{X/H}]_{\odot,r}} + y 10^{[\text{X/H}]_{\odot,s}}}\right), \label{eqn:new-elemental-delta}
\end{equation}
where the denominator is simply the previous (uncorrected) model fit.
Now, the true \rp\ fraction per element is
\begin{equation}
     f_{\text{X},r} = \frac{(x+\delta_{\text{X},r}) 10^{[\text{X/H}]_{\odot,r}}}{10^{[\text{X/H}]_*}} = \frac{x10^{[\text{X/H}]_{\odot,r}}}{x 10^{[\text{X/H}]_{\odot,r}} + y 10^{[\text{X/H}]_{\odot,s}}}. \label{eqn:new-frac}
\end{equation}
Notice that, although the two quantities in Equation \ref{eqn:true-frac} and \ref{eqn:new-frac} are different if $\delta_\text{X}\neq 0$, the latter is indeed the ``full'' \rp\ fraction.
Importantly, we have arrived at this expression with the assumption that the correction, $\delta_\text{X}$, goes proportionally to the \rp\ and \sproc\ components.
{A full discussion of model uncertainties and the systematic effect of changing how $\delta_\text{X}$ is distributed into the \rp\ and \sproc\ components can be found in Appendix \ref{sec:discussion/uncertainty}}.

\subsection{Abundances and Production Ratios}
\label{sec:abundancesandPR}

With the elemental \rp\ fractions as found using Equation \ref{eqn:true-frac}, we can now find the \rp-only equivalents of the observational abundances: 
\begin{equation}
\label{eqn:rprocessabd}
\begin{aligned}
    10^{[\text{X/H}]_{*,r}} &= f_{\text{X},r}10^{[\text{X/H}]_*} = (x+\delta_\text{X}) 10^{[\text{X/H}]_{\odot,r}} \\
    [\text{X/H}]_{*,r} &= \log_{10}(x+\delta_\text{X}) + [\text{X/H}]_{\odot,r}\\
   \log\epsilon(\text{X})_{*,r} &= \log_{10}(x+\delta_\text{X}) + [\text{X/H}]_{\odot,r} + \log\epsilon(\text X)_\odot.
\end{aligned}
\end{equation}
These \rp-only abundances allow us to find the evolution of the \rp\ elements over time and metallicity.
Furthermore, we can use these \rp-only abundances to find empirical \rp\ PRs in Equation \ref{eqn:radioactivedecay}.
The Th/X PRs are
\begin{equation}
\label{eqn:prestellarratio}
   \log\epsilon(\text{Th/X})_{0,r} = \frac{t}{46.7 \text{Gyr}} + \left(\log\epsilon(\text{Th})_* - \log\epsilon(\text X)_r\right)\\
\end{equation}
where $t$ is the time since the radioactive element was produced, $\log\epsilon\text{(Th)}_*$ is the observationally derived thorium abundance \citetalias[from][]{Botelho2019}, $\log\epsilon\text{(X)}_r$ is the \rp\ abundance of a stable \nc\ element X found in Equation \ref{eqn:rprocessabd}, and For disk stars, the ``production ratios'' are instead ZAMS abundance ratios.
These ZAMS ratios do not reflect a single event, but rather a cumulation or average of multiple \rp\ events which all contributed to the metals in the star's prenatal cloud. Therefore, we refer to these abundance ratios as ``pre-stellar'' \rp\ abundance ratios (PSRs) rather than true ``production ratios.''

\subsection{Propagating Statistical Uncertainties}
\label{sec:statisticaluncertainty}

The statistical uncertainties in this method come primarily from observations, namely the observational uncertainty on the elemental abundances and isochrone ages. We adopt the uncertainties on abundances that are reported in \citetalias{Bedell2018} and \citetalias{Botelho2019}, who both use a differential abundance method to obtain elemental abundances, which minimizes observational uncertainties.
The uncertainties on isochrone ages are taken from \citetalias{Spina2018}.

We employ a Monte Carlo (MC) method to propagate these uncertainties.
A new value for each elemental abundance is sampled from a normal distribution centered on the observational abundance with a standard deviation equal to the reported uncertainty in dex.
Abundance uncertainties typically assume a normal distribution in the logarithmic abundance space.
Therefore, our sampling is over the $\log\epsilon$ abundances.
For each draw, we perform the entire analysis as described above starting from Equation \ref{eqn:normalized_equation} all the way through to Equation \ref{eqn:prestellarratio}.
This process yields 5000 samples for $f_r$, $f_{\text{X},r}$, and $\log\epsilon(\text{X})_{*,r}$ for each star.
For Equation \ref{eqn:prestellarratio}, we also sample a value for the age of each star from a normal distribution centered on the isochrone age with a standard deviation equal to the reported uncertainty. We use this sampled age and the sampled \rp\ abundance ($\log\epsilon(\text{X})_{*,r}$) to find new Th/X$_r$ PSRs.
We repeat this calculation for 5000 samples of the age and abundance for each star to generate uncertainties on the PSRs.

We then compute the mean and standard deviation of the 5000 realizations for $f_r$, $f_{\text{X},r}$, $\log\epsilon(\text{X})_{*,r}$, and $\log\epsilon(\text{Th/X})_r$, adopting the standard deviation of the MC simulations as the statistical uncertainty for the calculated values.
It should also be noted that the random samples are drawn independently for all elements. However, the abundances of elements are seen to be highly correlated, and our uncertainties are therefore likely overestimated.

\subsection{Determining Rates}
\label{sec:odr}

One of the goals of this work is to investigate how the \rp\ contribution in the disk evolves over time.
We can analyze the trends of $f_r$, $f_{\text{X},r}$, $\log\epsilon(\text{X})_{*,r}$, and $\log\epsilon(\text{Th/X})_r$ over age and/or metallicity to determine the ``rate'' at which each of these quantities evolves.
To determine these rates, we linearly fit our results using orthogonal distance regression (ODR), namely with the python package \texttt{scipy.odr} \citep{Boggs1990}.
ODR allows us to find a fit while accounting for the uncertainty on both dependent and independent variables by assigning weights based on the error for each data point.
We use our MC-sampled uncertainties on $f_r$, $f_{\text{X},r}$, $\log\epsilon(\text{X})_{*,r}$, and $\log\epsilon(\text{Th/X})_r$ and the reported uncertainties on age and metallicity in our ODR fits.
The output of the ODR fit also yields its own uncertainty on the fitted parameters (here the slope and intercept of the line fit to the data).

%% file: discussion-total-r-process-fractions.tex
\subsection{Total \rp\ fractions}

\begin{figure*}[t!]
   \centering
   \includegraphics[width=0.48\textwidth]{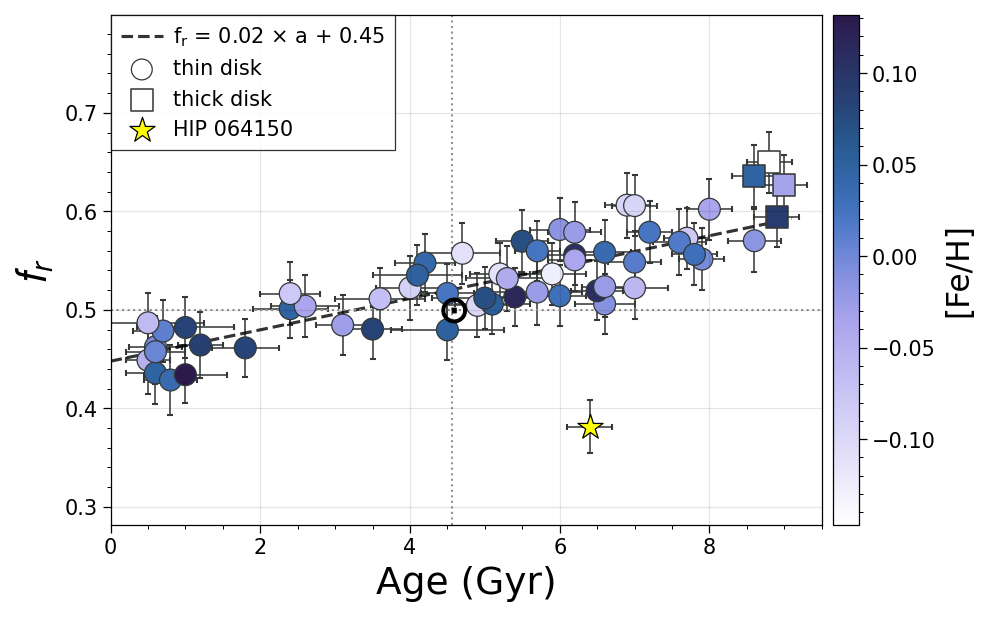} \hspace{2mm}
   \includegraphics[width=0.48\textwidth]{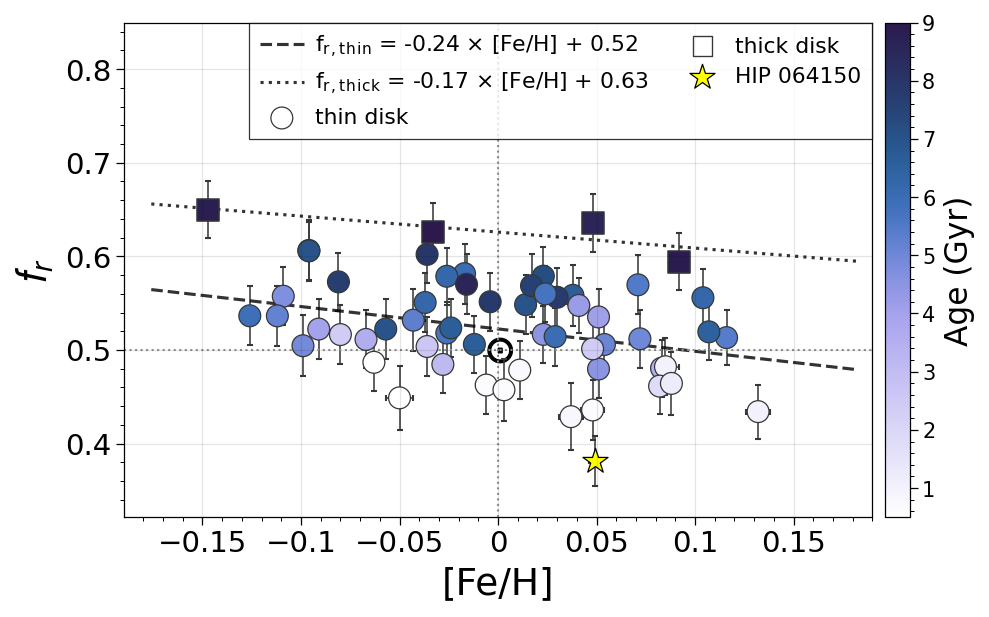}
   \caption{Total \rp\ fractions based on the abundances of 12 neutron-capture elements with observational uncertainties (discussed in Section \ref{sec:statisticaluncertainty}) as a function of age (left) and metallicity (right), colored by metallicity (left) and age (right). Thin-disk stars are represented by circular markers while thick-disk stars with squares. \textit{Left:} The fitted line reflects the ODR fit for the total \rp\ fractions for the thin-disk stars in the sample. The thick-disk stars are shown for reference but were excluded from this fit. \textit{Right:} ODR fits for both the thin and thick-disk populations are shown. In both plots, the Sun {(denoted by ``$\odot$'')} and the \sproc\ star HIP~064150 are shown for reference but are not included in any of the ODR fits. Error bars along $f_r$ reflect the uncertainty from the MC propagation of the observational uncertainty, found using the method described in Section \ref{sec:discussion/uncertainty}.
     }
   \label{fig:fxage}
   \vspace{3mm}
\end{figure*}

The total \rp\ fractions that we derive using the method described in Section \ref{sec:fractions_total} are shown in Figure \ref{fig:fxage} as a function of age and \fe.
These fractions reflect the overall contribution by the Solar \rp\ pattern to each star's abundance pattern.
We verify that our results in Figure~\ref{fig:fxage} are reasonable by confirming that the Sun's \rp\ fraction occurs at exactly 50\%.
In addition, HIP~064150 displays an abnormally high total abundance of \sproc\ elements in its spectra (as also noted by \citetalias{Botelho2019} and \citetalias{Spina2018}), and as such, it is expected to have the lowest \rp\ fraction under our method. Our results confirm its \sproc\ enhancement, as HIP~064150 has the lowest $f_r$ value of any star in this sample and is an outlier among stars of similar age.

We use ODR to fit a simple line to each of the $f_r$ trends of only the thin-disk stars, and the resulting rates (slopes) over age and metallicity are reported in the ``Total'' rows in Tables \ref{tab:fr_age} and \ref{tab:fr_feh}, respectively. The reported rate uncertainties are the 1-$\sigma$ standard deviations of the estimated parameters (slope and intercept) of the ODR fit.
The uncertainty from the ODR fit is based on the uncertainties propagated to the $f_r$ values, as discussed in Section \ref{sec:statisticaluncertainty}.
These Monte--Carlo-propagated uncertainties constitute the $f_r$ errorbars in Figure \ref{fig:fxage} (and likewise for many of the following figures).
We exclude the thick-disk stars from the ODR \frage\ fits owing to their likely difference in nucleosynthetic history compared to the thin disk \citep{Tautvaisiene2021}.
In addition, their narrow age range prevents finding a meaningful fit to the \frage\ evolution of the thick disk uniquely.

    \input{Tables/fr_age.tex}


    \input{Tables/fr_feh.tex}

Our $f_r$--age results indicate that older stars contain a higher overall fraction of neutron-capture elements that were produced by the \rp\ than younger stars, with the \rp\ fraction\ decreasing at a rate of $\sim$1.6\% per Gyr to a present-day fraction of $f_r = 44.8\%$, which should reflect the expected average \rp\ fraction of stars born today in the thin disk.
{The decreasing \rp\ fraction over time implies that the average, relative production by the \sproc\ is consistently stronger than that of the \rp, at least over the last nine-Gyr history of the MW thin disk.
The \rp\ production rate could be constant while the \sproc\ production rate increases, the \rp\ could decrease while the \sproc\ stays constant, or the \sproc\ could otherwise change at a rate relatively faster than the \rp.}
{Given the evolution of main \sproc\ enrichment from low-intermediate mass asymptotic giant branch (AGB) stars,
the first or last cases are more likely.}
{The thin disk and its first stars are thought to have formed $\sim$8--10~Gyr ago \citep{Haywood2013,Haywood2016}, with the first \sproc\ feedback from the heaviest intermediate-mass AGB stars occurring within 1~Gyr of star formation. However, the dominant source of main \sproc\ enrichment is thought to come from stars in the 1.5--3 $M_\odot$ range, which would occur $\sim$0.5--3~Gyr after initial star formation \citep{Karakas2014,Karakas2016}. The \sproc\ dependence on stellar mass means that the dominant main \sproc\ enrichment would have turned on $\sim$5--8~Gyr ago, with enrichment from lower-mass progenitors increasing at later times, leading to a potential increase in the overall \sproc\ enrichment rate, since the initial mass function peaks at low stellar mass \citep[e.g.,][]{Schaller1992}.}
{Therefore, it is likely that \sproc\ production is increasing over time, and at a relatively faster rate than the \rp. 
However, due to large uncertainties in the delay times and yields associated with \rp\ production, it is unclear whether the \rp\ production rate itself is decreasing, remaining constant, or increasing (at a slower rate than the \sproc) based on the fractions alone (also see Section \ref{sec:abundances}).}
Assuming a constant relative production rate by the \emph{r} and {\sproc es} (i.e., extrapolating our fit), we find the age at which $f_r=1$---in other words, the age at which 100\% of the neutron-capture elements would be \rp\ in origin.
We stress that such an extrapolation is a purely mathematical and hypothetical exercise that we perform as a thought experiment.
We find that $f_r=1$ at about 35~Gyr, reaching about 67\% at 13.7 Gyr, implying that, at their current production rates, neither the \rp\ nor the \sproc\ would have ever been the sole producer of \nc\ elements in the thin disk.

We similarly perform a fit of the total \rp\ fraction against \fe. Unlike the \frage\ trends, the \frfe\ behavior of the thick-disk stars is markedly offset from the thin-disk ones.
While there are only four thick-disk stars in this sample, they span the range of \fe, allowing us to construct a separate \frfe\ fit for the thick-disk population. Uncertainties on thick disk rates and intercepts are generally higher due to the smaller sample size.
{The slopes, intercepts, and their respective uncertainties are listed in the ``Total'' row of Table \ref{tab:fr_feh}.}
The thin and thick-disk \frfe\ rates are relatively similar (within 1-$\sigma$ uncertainty), but the thick disk shows distinctly higher values for $f_r$, likely owing to their higher ages.
As a function of \fe, the difference between the thin and thick disk is stark; the average total $f_r$ in the thick disk is $63\%$, $\sim$10\% higher than the average of $f_r = 52\%$ in the thin disk.
Our results indicate a decrease in the total \rp\ fraction with \fe\ at a rate of $24\%\pm 9\%$ and $17\%\pm 10\%$ per dex \fe\ in the thin and thick disks, respectively.
While the uncertainties on the slopes are high, there is a hint of a decrease in \rp\ fraction with metallicity for both the thin and thick disks, though the trend is more significant with age. 
Again this decreasing trend with metallicity implies a stronger \sproc\ production over \rp\ production but per SNe event (\fe) instead of time. Though there is no strong age--metallicity trend in this sample, the qualitative agreement of decreasing $f_r$ trends for both metallicity and age verifies the general consensus that metallicity increases over time.
We perform the same extrapolation of our \frfe\ fits to find the \fe\ for which $f_r=1$.
For the thin disk, this $f_r=1$ intercept occurs at $\fe = -2.0\pm0.2$, while the thick disk intercepts at $\fe = -2.2\pm0.2$.
There is evidence of \sproc\ production at very low metallicities, specifically in the MW halo stars, and we therefore might struggle to imagine a well-mixed environment at $\fe\sim -2$ in which there has been no \sproc\ enrichment. Can the \rp\ fraction ever truly be 100\%?
Studies have shown that the \emph{thick} disk could have been formed in a pure \rp\ environment below $\fe\sim-0.8$ \citep{Tautvaisiene2021}. However, some GCE models for the \emph{thin} disk predict a more constant \emph{r}-to-\sproc\ ratio at these metallicities \citep{Pagel1997,Prantzos2018}, indicating that the trend cannot be extrapolated to the $f_r=1$ intercept at $\fe\sim -2.0$.
Therefore, these $f_r=1$ intercepts can be better understood as an indication of the limit at which the \frfe\ relation can no longer be represented by a constant rate.

\begin{figure*}[hbt!]
   \centering
      \includegraphics[width=0.98\textwidth]{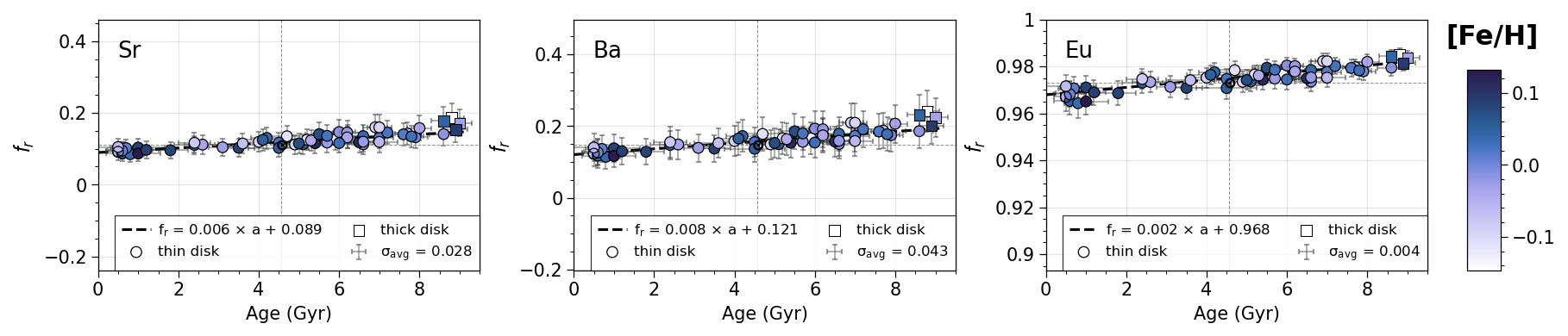}
      \vfil
   \includegraphics[width=0.98\textwidth]{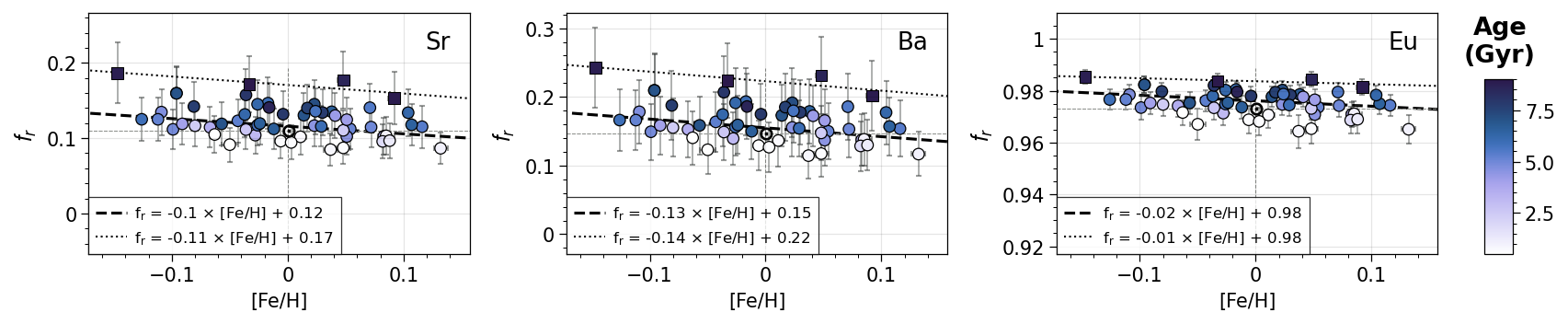}
   \caption{
   {\textit{Top:} Trends of \rp\ fractions with isochrone age for Sr, Ba, and Eu for the stars in our sample, colored by metallicity. The black dashed fit lines represent the ODR fit to the thin-disk stars. The average $f_r$ uncertainty, $\sigma_{avg}$, is also shown {across all stars for each elemental ratio}. }
 {\textit{Bottom:} Trends of \rp\ fraction with metallicity colored by age for Sr, Ba, and Eu for the stars in our sample. ODR fits are shown for the thin-disk (black dashed fit line) and thick-disk (black dotted fit line) populations separately.
 In all plots, error bars along $f_r$ reflect the uncertainty from the MC propagation of the observational uncertainty.
  The grey horizontal and vertical dashed lines denote Solar values, intersecting at the ``$\odot$'' symbol.}
}
\label{fig:fr}
\end{figure*}

GCE models predict that chemical enrichment does not happen homogeneously below $\fe\approx-2.5$ (\citealt{Kobayashi2020}, hereafter referred to as \citetalias{Kobayashi2020}), at which point stellar abundances would trace local enrichment events rather than global enrichment averages.
The intercepts we find are ``late'' compared to when enrichment is expected to diverge from homogeneity, which may be an indication that inhomogeneity extends to higher metallicities for \nc\ elements.
In this vein, it is helpful to consider the $f_r$ trends not just as the evolution of the \rp, but also as the evolution of the \sproc\ (or other, non-\rp\ contributions). GCE models theorize that main \sproc\ enrichment from intermediate-mass AGB
stars turns on as a main elemental contributor around $\fe\sim-2.0$ \citepalias{Kobayashi2020}.
Our \frfe\ results qualitatively agree with this prediction from GCE models.
However, we acknowledge that our sample covers a very narrow range in metallicity, and, while we cannot definitively claim that these trends are valid down to $\fe\sim-2.0$, this agreement could corroborate our results.

%% file: Tables/fr_age.tex
\begin{table}[t!]
\caption{Slopes and intercepts from the ODR fits for $f_r$ (total) and $f_{\text{X},r}$ (element-wise) versus age. The fit was performed for only the thin-disk stars, additionally excluding the \sproc\ anomalous star and the Sun. We also report the age at which the fits reach $f_r=1$ (total) and $f_{\text{X},r}=1$ (element-wise).}
\label{tab:fr_age}
\centering
\begin{tabular}{lccc}
\hline\hline
X & slope (Gyr$^{-1}$) & intercept & $f_r=1$ (Gyr) \\
\hline
Total & $0.016 \pm 0.001$ & $0.448 \pm 0.007$ & $34.7 \pm 0.4$ \\
\hline
Sr & $0.006 \pm 0.001$ & $0.089 \pm 0.003$ & $144.0 \pm 0.4$ \\
Y & $0.013 \pm 0.001$ & $0.239 \pm 0.006$ & $\phantom{0}58.3 \pm 0.4$ \\
Zr & $0.010 \pm 0.001$ & $0.158 \pm 0.004$ & $\phantom{0}84.4 \pm 0.4$ \\
Ba & $0.008 \pm 0.001$ & $0.121 \pm 0.003$ & $109.3 \pm 0.4$ \\
La & $0.012 \pm 0.001$ & $0.207 \pm 0.005$ & $\phantom{0}66.4 \pm 0.4$ \\
Ce & $0.010 \pm 0.001$ & $0.154 \pm 0.004$ & $\phantom{0}86.9 \pm 0.4$ \\
Pr & $0.016 \pm 0.001$ & $0.457 \pm 0.007$ & $\phantom{0}34.4 \pm 0.4$ \\
Nd & $0.016 \pm 0.001$ & $0.370 \pm 0.007$ & $\phantom{0}40.5 \pm 0.4$ \\
Sm & $0.014 \pm 0.001$ & $0.624 \pm 0.007$ & $\phantom{0}27.2 \pm 0.5$ \\
Eu & $0.0016 \pm 0.0002$ & $0.968 \pm 0.001$ & $\phantom{0}20.4 \pm 0.5$ \\
Gd & $0.009 \pm 0.001$ & $0.789 \pm 0.005$ & $\phantom{0}23.1 \pm 0.5$ \\
Dy & $0.006 \pm 0.001$ & $0.858 \pm 0.003$ & $\phantom{0}21.0 \pm 0.5$ \\
\hline
\end{tabular}
\end{table}

%% file: Tables/fr_feh.tex
\begin{table*}[th!]
\caption{Slopes and intercepts from the ODR fits for $f_r$ (total) and $f_{\text{X},r}$ (element-wise) with \fe. The fit was performed for both the thin and thick-disk stars separately, again excluding the \sproc\ anomalous star and the Sun from both. We also report the \fe\ at which the fits reach $f_r=1$ (total) or $f_{\text{X},r}=1$ (element-wise) for both populations.}
\label{tab:fr_feh}
\centering
\begin{tabular}{l ccc ccc}
\hline\hline
X & \multicolumn{3}{c}{Thin disk} & \multicolumn{3}{c}{Thick disk} \\
    & slope (dex$^{-1}$) & intercept & $f_r=1$ (dex) & slope (dex$^{-1}$) & intercept & $f_r=1$ (dex)\\
\hline
Total & $-0.24 \pm 0.09$ & $0.522 \pm 0.006$ & $-2.00\pm0.18$ & $-0.17 \pm 0.10$ & $0.626 \pm 0.009$ & $-2.19\pm0.23$ \\
\hline
Sr & $-0.10\pm0.04$  & $0.116\pm0.002$ & $-8.75\pm0.32$ & $-0.11\pm0.06$ & $0.171\pm0.005$ & $-7.32\pm0.42$ \\
Y  & $-0.21\pm0.08$ & $0.296\pm0.005$ & $-3.43\pm0.26$ & $-0.19\pm0.10$  & $0.394\pm0.009$ & $-3.26\pm0.32$ \\
Zr & $-0.16\pm0.06$ & $0.201\pm0.004$ & $-5.03\pm0.29$ & $-0.16\pm0.08$ & $0.282\pm0.007$ & $-4.40\pm0.36$  \\
Ba & $-0.13\pm0.05$ & $0.155\pm0.003$ & $-6.62\pm0.31$ & $-0.14\pm0.07$ & $0.223\pm0.006$ & $-5.63\pm0.40$  \\
La & $-0.19\pm0.07$ & $0.259\pm0.005$ & $-3.97\pm0.27$ & $-0.18\pm0.09$ & $0.352\pm0.008$ & $-3.53\pm0.33$ \\
Ce & $-0.15\pm0.06$ & $0.196\pm0.004$ & $-5.25\pm0.29$ & $-0.16\pm0.08$ & $0.275\pm0.007$ & $-4.46\pm0.36$ \\
Pr & $-0.24\pm0.09$ & $0.531\pm0.006$ & $-1.97\pm0.18$ & $-0.18\pm0.09$ & $0.633\pm0.009$ & $-2.09\pm0.21$ \\
Nd & $-0.24\pm0.09$ & $0.441\pm0.006$ & $-2.37\pm0.21$ & $-0.19\pm0.10$  & $0.547\pm0.009$ & $-2.36\pm0.24$ \\
Sm & $-0.20\pm0.08$  & $0.691\pm0.005$ & $-1.54\pm0.12$ & $-0.13\pm0.07$ & $0.771\pm0.007$ & $-1.73\pm0.14$ \\
Eu & $-0.02\pm0.01$ & $0.976\pm0.001$ & $-1.13\pm0.03$ & $-0.01\pm0.01$ & $0.984\pm0.001$ & $-1.42\pm0.06$ \\
Gd & $-0.13\pm0.05$ & $0.835\pm0.003$ & $-1.27\pm0.07$ & $-0.07\pm0.04$ & $0.883\pm0.004$ & $-1.57\pm0.09$ \\
Dy & $-0.09\pm0.03$ & $0.891\pm0.002$ & $-1.20\pm0.05$  & $-0.05\pm0.03$ & $0.924\pm0.003$ & $-1.51\pm0.07$ \\
\hline
\end{tabular}
\end{table*}

%% file: discussion-elemental-r-process-fractions.tex
\subsection{Element-wise \rp\ fractions}
\label{sec:elementalfractions}

In addition to the stars' total \rp\ fractions, we also find the \rp\ fractions and rates for 12 \nc\ elements, as described in Section \ref{sec:fractions_elemental}. 
\added{The top and bottom panels of Figure \ref{fig:fr} show the element-wise \rp\ fractions (Equation \ref{eqn:true-frac}) for Sr, Ba, and Eu for all stars in our sample as a function of age and metallicity, respectively.}
\added{(See Figures \ref{fig:rfage_all} and \ref{fig:rfFe_all} in Appendix \ref{sec:fullfigures} for figures depicting all 12 \nc\ elements.)}
We also use the same ODR method (described in Section \ref{sec:odr}) as was used for the \rp\ fractions to now find the rates at which each element changes relative to age (time) and \fe. Again, for the rates relative to age, we only fit the thin-disk stars. 
The elemental \rp\ fraction rates relative to age and \fe\ are reported in Tables \ref{tab:fr_age} and \ref{tab:fr_feh}, respectively.

As a function of age, individual elements show different rates relative to each other and to the rate of the total \rp\ fraction, which could indicate a time-dependent evolution in the \rp\ (and/or \sproc) pattern.
All of the elements have a positive slope with age, meaning decreasing \rp\ contributions towards present-day, in agreement with the total \frage\ trend.
As with the total \rp\ fraction, the decrease in the element-wise \rp\ fraction is an indication of relatively increasing contributions from the \sproc\ (or, more specifically, the non-\rp), driving the \rp\ fractions down over time and metallicity.
Most of the elements have an \rf\ evolution relative to age of $\approx$1.0--1.5\% per Gyr.
Over \fe, the elemental fractions decrease at rates between $\approx$10--20\% per dex \fe\ in the thin disk.
{Eu is an exception, decreasing at a rate of only $\sim$0.2\% per Gyr in time and 2\% per dex over \fe.}
Pr and Nd have \fxrage\ rates of exactly $1.6\%$ per Gyr, the same as the total \rf, which may be a consequence of these two elements having \rp\ fractions closest to 50\%.
These two elements also display the same \fxrfe\ rate as the total \frfe\ rate (24\%).

As we did with the total \rp\ fractions, we find the $f_r=1.0$ intercepts for the \fxrfe\ rates. Element-wise, the $f_r=1.0$ intercept represents the mathematical limit that implies 100\% pure \rp-origin of each of the elemental abundances. 
The \rp\ pattern at $f_r=1$ is not necessarily the Solar \rp\ pattern, since $f_r=1$ does not specify the actual abundance of each element.
While the intercepts for the total \rp\ fractions provide insight into the homogeneity of \rp\ enrichment in the disk, the intercepts for element-wise fractions can be interpreted in the lens of the type of \rp\ source---the point before which elements would have to come from an intermittent or ``bursty'' source rather than a steady source. Bursty sources would result in non-linear production rates, and since different elements have different primary production processes and sites, individual $f_r=1$ intercepts provide insight to the \fe\ limit of steady production for a given element.
Unlike the $f_r=1.0$ intercepts for the total \rf, which present a challenge to justify physically, it is easier to argue that certain individual \nc\ elements may be produced nearly $\approx$100\% by the \rp\ prior to a certain age/metallicity depending on what their primary \sproc\ and \rp\ production channels are.
For example, elements whose \sproc\ contributions primarily come from sources with longer delay times than their primary \rp\ sources could be produced almost entirely by the \rp\ before the \sproc\ source turns on.

Because we lack a complete understanding of \rp\ sites and delay times, we can again recast our interpretation of the element-wise \rp\ evolution in terms of the \sproc, whose sources are better understood \citep{Bisterzo2011,Travaglio2001}.
There still exist uncertainties in the astrophysical \sproc, but constraints on the nuclear physics of the \sproc\ narrow down \sproc\ production pathways, which is not the case for the \rp.
GCE models theorize that main \sproc\ enrichment from intermediate-mass AGB stars begins in force around $\fe\sim-2.0$, while limited \sproc\ enrichment from low-mass AGB stars turns on around $\fe\sim-1.5$ \citepalias{Kobayashi2020}.
Therefore, elemental $f_r=1.0$ intercepts at $\fe\gtrsim-2.0$ may indicate that the primary \sproc\ contribution to an element's total abundance can be reasonably represented by steady \sproc\ enrichment from AGB stars or \sproc\ sources with similar delay times.
Similarly, elemental intercepts at $\fe\lesssim-2.0$ may indicate the need for a boost in \sproc\ enrichment from short-delay-time sources, such as electron-capture SNe (ECSN), at lower metallicities. 


We find that the thin disk $f_r=1.0$ intercepts for the lighter \nc\ elements (Sr--Ce) are lower than the $\fe\approx-2.5$ limit for homogeneous enrichment \citepalias{Kobayashi2020}, with intercepts for all these elements occurring at $\fe<-3.0$.
Elements near the first \sproc\ peak (Sr--Zr) are thought to have steady enrichment from intermediate-mass AGB stars via the main \sproc, while those near the second peak (Ba--Ce) are thought to be enriched primarily from low-mass AGB stars which have later turn-on times.
Since the intercepts we find for these elements occur earlier than the turn-on time for AGB stars, we can at most only trust our extrapolation for the \rf\ to $\fe\sim-2.0$, before which \sproc\ enrichment may be expected to come from a non-steady source.
The remaining lanthanide elements (Pr--Dy) have $f_r=1.0$ intercepts around $-2.0<\fe<-1.0$.
These intercepts occur in the homogeneous enrichment regime, which may be an indication that the \sproc\ contributions for these elements come primarily from steady sources with later \sproc\ turn-on times. 
Pr intercepts $f_r=1.0$ at $\fe\sim-2$, which would correspond to main \sproc\ turn-on from intermediate-mass AGB stars. 
Nd intercepts within the homogeneous enrichment regime ($-2.5<\fe<-2.0$), which is too early to be explained by AGB stars, and could point to enrichment at lower metallicities that comes from an alternate \sproc\ source or another process (e.g., the \textit{i-}process).
The remaining elements (Sm, Eu, Gd, Dy) have the highest \rp\ fractions and have $f_r=1.0$ intercepts at $-1.5\lesssim\fe\lesssim-1.0$ in the thin disk, which is consistent with having \sproc\ enrichment that primarily comes from low-mass AGB stars.

In the thick disk, we find that the \frfe\ rates for Sr--Nd fall well within $1\sigma$ of their thin-disk \frfe\ rates. On the other hand, elements heavier than Nd (Sm--Dy) have thick-disk rates that differ from their thin-disk rates by $\gtrsim1\sigma$, with thick-disk slopes decreasing at a slower rate than their thin-disk counterparts.
Shallower thick-disk slopes mean the \rf\ is changing at a slower rate in the thick disk than the thin disk, indicating that the contributions from other processes responsible for driving the \rf\ down in the thin disk are not as prominent in the thick disk.
Notably, the \frfe\ thick-disk rate for Eu is $1\sigma$ consistent with zero (constant \rf), while Sm, Gd, and Dy are 2-$\sigma$ consistent with zero, indicating a nearly constant thick-disk \rf\ for these \nc\ elements.
We note that in both the thin and thick disk, Eu has by far the shallowest slope, which implies that Eu may have a different \rp\ enrichment history than even the other primarily-\rp\ elements (a possibility also noted by \citealt{Guiglion2018}).

%% file: discussion-r-process-abundances.tex
\subsection{\rp\ abundances}
\label{sec:abundances}

\begin{figure*}[thb!]
   \centering
   \includegraphics[width=0.98\textwidth]{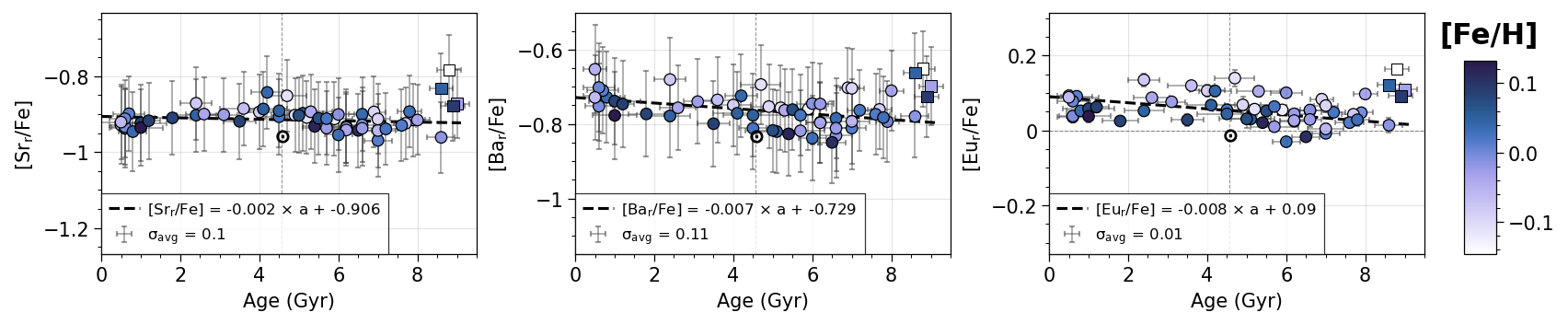}
   \vfil
      \includegraphics[width=0.98\textwidth]{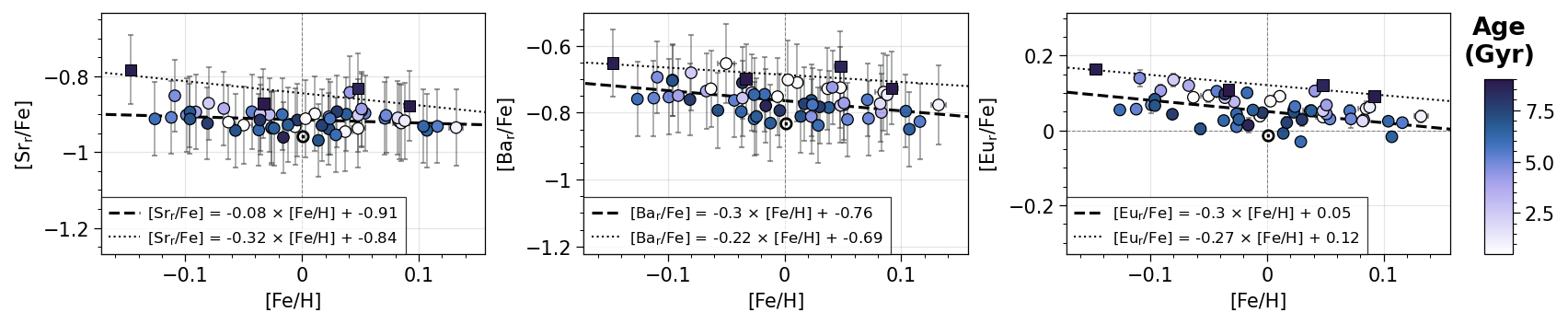}
   \caption{{\textit{Top:} The \rp\ abundance ratios for Sr, Ba, and Eu relative to age for all stars in our sample, colored by \fe.} Circular markers indicate thin-disk stars while squares indicate thick-disk stars.
   The average [X$_r$/Fe] uncertainty, $\sigma_{avg}$, is also shown {across all stars for each elemental ratio}. 
   \textit{Bottom:} The \rp\ abundance ratios  for Sr, Ba, and Eu, relative to \fe\ and colored by isochrone age.
   ODR fits are shown for the thin-disk (black dashed fit line) and thick-disk (black dotted fit line) populations separately.
   In all plots, error bars along [X$_r$/Fe] reflect the uncertainty from the MC propagation of the observational uncertainty.
Here, the Solar symbol, $\odot$, denotes the \rp\ abundance of the Sun, $[\text{X}_r/\text{Fe}]_\odot$, as found using our method, {while the grey horizontal dashed line denotes the total [X/Fe]$_\odot$ at 0}.
   }
   \label{fig:abd}
\end{figure*}

Ultimately, the purpose of obtaining \rp\ fractions is to determine the absolute amount of the observed \nc\ abundances that were produced solely by the \rp\ for use in determining PRs (discussed in Section \ref{sec:prestellar_ratio}). Using the element-wise \rf s from the previous section, we now find the \rp-only abundances, [X$_r$/H] and [X$_r$/Fe].
Instead of investigating the [X/Fe]--age trends using the \emph{total} elemental abundances as was done by \citetalias{Spina2018}, we perform a modified analysis using the \rp-only abundances ([X/Fe]$_r$) and determine the \xrfeage\ rate for each element.
{The top and bottom panels of Figure \ref{fig:abd} show the \rp-only [X/Fe] abundances for all stars in our sample for Sr, Ba, and Eu} as functions of age and metallicity, respectively.
{The full figures displaying all 12 \nc\ elements can be found in Figures \ref{fig:abd_age_all} and \ref{fig:abd_Fe_all} in Appendix \ref{sec:fullfigures}, with the slopes and intercepts of the ODR fits reported in Tables \ref{tab:rabd_age} and \ref{tab:rabd_feh}.}
We find that once the \sproc\ contamination is removed from the sample, [X/Fe]$_r$ for the majority of the elements has much less dependence on age than the total [X/Fe] does, resulting in very little correlation between the \xrfeage\ rates and the \rf.
We find that the \xrfeage\ rate is consistent with zero within $1\sigma$ for five elements (Zr, La, Ce, Sm, Gd) and within $2\sigma$ for Sr, Pr, and Nd.
{The remaining four elements (Y, Ba, Eu, Dy) have rates within $1\sigma$ of $-0.006$ dex~Gyr$^{-1}$ (as does Nd).}
We note that Pr is the only element whose \xrfeage\ slope is $>1$$\sigma$ positive at $0.004\pm0.003$~dex~Gyr$^{-1}$.
Since our method aims to remove \sproc\ (more accurately, non-\rp) contributions from total abundances, the leveling of the slopes following \sproc\ removal is likely an indication that the primary driver of the temporal evolution of the total [X/Fe] abundances is \sproc\ enrichment {from AGB stars (see Section \ref{sec:elementalfractions})}, while \rp\ enrichment exhibits less evolution.
{Based on the dominant \sproc\ production channels for different elements and our results from Section \ref{sec:elementalfractions}, our method appears to remove \sproc\ contributions from AGB stars, but may not fully remove contributions from other sources.}
There is strong evidence that the \rp\ pattern is robust, based on the surprising agreement between the Solar \rp\ component and the abundance patterns of \rp-rich stars at very low metallicities \citep{Cowan2021,Roederer2022}.
However, it is less clear if the enrichment \emph{rate} by the \rp\ is constant. At least that for the MW thin-disk stars, it appears that the enrichment rate by the \rp\ is independent of time, implying stochastic delay-times in \rp\ sources and/or efficient mixing \citep{Brauer2021,Cote2019b,Cote2019c,Thielemann2026}.

We note that there appears to be some structure in the \xrfeage\ correlations, also visible in the total abundances (see Figure 5 in \citetalias{Spina2018}), in which the abundances of stars younger than the {Sun} appear to follow a linear correlation with age while those older than the {Sun} may be better modeled by a higher-order or piecewise function. This structure is particularly prominent in Sr--Zr and Sm--Gd, with Ba--Ce and Nd exhibiting a similar structure but to a lesser extent. Along with its positive \xrfeage\ slope, Pr is also the notable exception with regard to this structure and appears to be fit well by a linear model over the full span of ages. A larger sample would help clarify if there is true structure in the \xrfeage\ rates for these elements in the Solar metallicity regime or if the structure a product of small-sample statistics.

We then examine the trends of [X/Fe]$_r$ with \fe. The \xrfefe\ trends provide insight into the average \rp\ enrichment rate relative to SNe rate in the population, presented in {the bottom panel of Figure \ref{fig:abd} with rates and intercepts reported in Table \ref{tab:rabd_feh} {in Appendix \ref{sec:fullfigures}}}. All thin and thick disk \xrfefe\ slopes are negative, spanning the range $-0.62$ to $-0.06$~dex per dex \fe. Half of the elements in our sample (Zr, Ba, Sm, Eu, Gd, Dy) evolve at rates between $-0.35$ and $-0.20$ dex per dex \fe.
The two lightest elements, Sr and Y, have rates $>$$-0.10$, which are the shallowest \xrfefe\ rates in the thin disk. Shallower rates may indicate \rp\ production that follows a similar timescales to enrichment by SNe. The La--Nd elements, on the other hand, decrease at rates $>$0.50, indicating potential divergence in the \rp\ production rates for these elements relative to the enrichment rate by SNe. The steeper rates may be an indication of \rp\ enrichment from multiple sources that vary in delay times and yield.

%% file: discussion-pre-stellar-ratio.tex
\subsection{The \emph{r-}Process Pre-stellar Ratio}
\label{sec:prestellar_ratio}

Within the assumptions of our two-component model, the decontaminated stable-element abundances reflect only the portion of the stable \nc\ elements which were produced by the \rp. We can now directly use these \rp\ abundances in Equation \ref{eqn:radioactivedecay} along with the given stellar age to find the Th/X abundance ratios at ZAMS.
{We reiterate that for the disk stars, the ZAMS abundance ratios do not reflect single-event PRs, but rather a culmination of multiple \rp\ events contributing to the PSR.}
We use Equation \ref{eqn:prestellarratio} to find the \rp-only PSR of our sample using the corrected, \rp-only abundances from the previous section.
{The PSRs relative to age and \fe\ are shown in the top and bottom panels of Figure \ref{fig:pr}. (The figures depicting all 12 reported \nc\ elements can be found in Appendix \ref{sec:fullfigures}, with rates and intercepts reported in Tables \ref{tab:pr_age} and \ref{tab:pr_feh}.)}
We note that the outlier with the low Th/X ratios in the \psage\ plots is HIP~101905, which we find kinematically unremarkable and chemically consistent with the rest of the sample aside from its low Th ratio (also noted in \citetalias{Botelho2019}).

We find that the PSRs have relatively flat rates relative to age across the 9-Gyr age range, with all age slopes falling within $\sim1\sigma$ of 0 aside from Ba and Nd. 
{The absolute values of the \psage\ slopes are all less than 0.01 dex per Gyr.}
The universal flat trends indicate that the enrichment rate of thorium is similar enough to the \rp\ enrichment rates of other \nc\ elements in this sample that a constant average PSR could reasonably be assumed in the thin disk for many of the elements. These flat rates have implications for incorporating actinides into GCE models, as it supports the use of an average PSR for the thin disk.
However, the flat PSR distribution is a reflection of the sum of enrichment from all \rp\ sources. Therefore, while it is tempting to conclude from the flat rate that thorium is produced by the same \rp\ events responsible for production of the stable \nc\ elements 
in the thin disk, this conclusion cannot be definitively determined from thin-disk abundances alone.

\begin{figure*}[t!]
   \centering
   \includegraphics[width=0.98\textwidth]{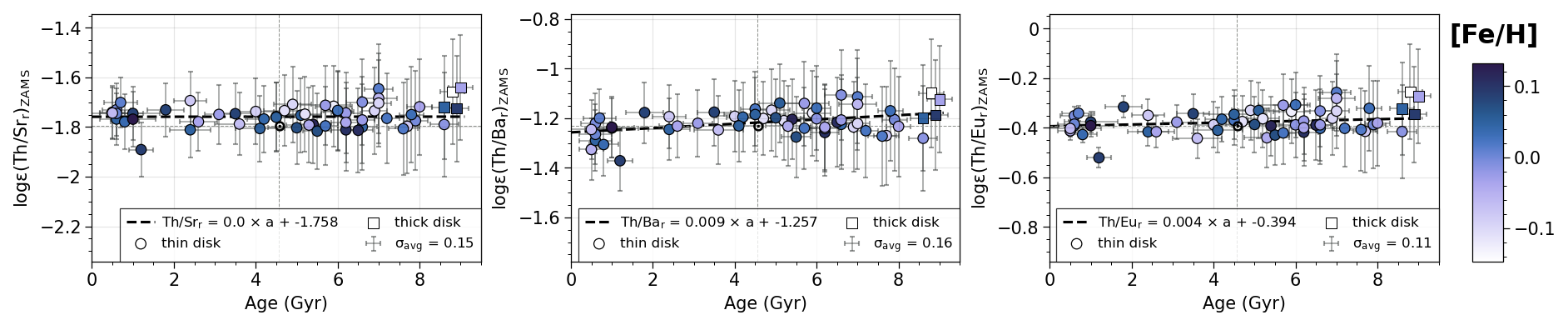}
   \vfil
      \includegraphics[width=0.98\textwidth]{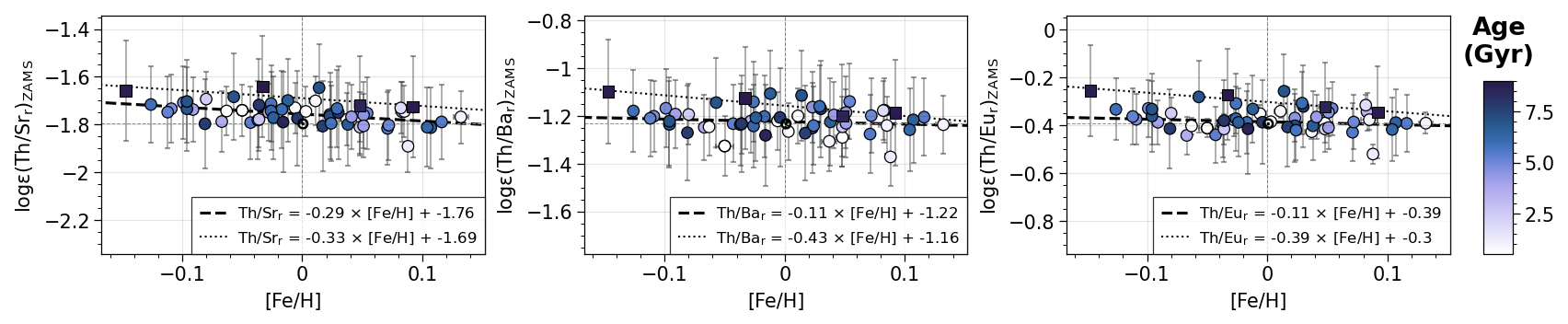}
   \caption{All PSR subplots span a $y$-axis range of 1.0~dex. 
   {\textit{Top:} PSRs for Sr, Ba, and Eu plotted against stellar age.}
      {ODR fits are shown for the thin disk (black dashed fit line).}
         The average $\log\epsilon(\text{Th/X}_r)_\text{ZAMS}$ uncertainty, $\sigma_{avg}$, is shown in each subplot. 
         \textit{Bottom:} The PSRs {for Sr, Ba, and Eu} plotted against \fe\ for the thin and thick disk, colored by age in Gyrs.
   {ODR fits are shown for the thin-disk (black dashed fit line) and thick-disk (black dotted fit line) populations separately.}
         {In all plots, the error bars along $\log\epsilon(\text{Th/X}_r)_\text{ZAMS}$ reflect the uncertainty from the MC propagation of the observational uncertainty. Large uncertainties for older stars are a direct consequence of the large proportionality constant in the cosmochronometry equations (e.g., Equation \ref{eqn:absage}).}
  The Solar symbol, $\odot$, and the associated grey horizontal and vertical dashed lines {denote our PSR measurements for the Sun}.
  }
   \label{fig:pr}
\end{figure*}

On the other hand, the PSRs we derive in this work show a range of rates relative to \fe\ that are not always consistent with 0.
We might expect elements within each \nc\ peak or which are closely adjacent to each other to have similar PSR evolutions with \fe, as neighboring elements are typically co-produced.
Indeed, the PSRs with respect to Sr and Y associated with the first \nc\ peak share the same rate (among thin-disk stars), indicating that Sr and Y likely share the same \rp\ production channels. Similarly, elements near the second \sproc\ peak, La and Ce, also have the same PSR-vs.-\fe\ rate as one another.
However, Zr and Ba do not follow the trends with their neighbors (Sr and Y, La, and Ce, respectively) with slopes that are flatter than the other elements in their respective peaks.
These flatter slopes indicate that their \rp\ production correlates more closely with thorium than the other \sproc-peak elements and implies that between these groups of elements, \rp\ production may occur in different sites or have different dependencies as well.
Zr has a more positive \fe\ rate than Sr and Y, which could mean that it has contributions from a process that is not accounted for in our method \citep[e.g., the \textit{p-}process, which can produce $^{96}\text{Zr}$ for example][]{Bisterzo2014} that boosts the non-\sproc\ abundance of Zr at higher metallicities.
However, the Th/Zr production ratio is consistent with 0 within $1\sigma$, which could indicate that we have more successfully accounted for any non-\rp\ contribution to Zr and have isolated a portion that is uniquely correlated with Th production.
A similar argument can be made the for flat-within-uncertainty trend of the Th/Ba production ratio, while La and Ce show moderately positive trends.
This difference could indicate that Ba is not being enriched by the same \rp\ channels as La and Ce at higher \fe\ or that some portion of Ba is being produced by a different \rp\ source at lower \fe.
There is also an anti-correlation of Th with La, Ce, and Pr such that at higher metallicities, there is less La, Ce, or Pr per Th (or more Th per La, Ce, or Pr), potentially indicating a weakening of the \rp\ over metallicity to a more ``limited-\emph{r}'' regime that preferentially produces the Sr--Zr region.
On the other hand, these elements are those with stronger contribution by the \sproc, and our method may not have sufficiently removed the contamination from them.
Going to heavier elements, Sm and Dy also display trends in their PSRs consistent with Th co-production.
The Th/Nd trend is borderline significant, showing a positive trend, while the Th/Gd over \fe\ is more strongly negative. Contrary to the case with La, Ce, and Pr, the negative trend with Gd suggests a weaker Th (and/or stronger Gd) at higher metallicities.

Recent studies have observed that the Th/Eu (total) ratio appears to evolve with time (\cite{Azhari2025}, hereafter referred to as \citetalias{Azhari2025}). \citetalias{Azhari2025} noted that their sample, which spans an age range of $\sim$0.3--10~Gyr, exhibits an evolution in $[\text{Th/Eu}]_\text{ZAMS}$ at a rate of $\simeq$0.10~dex per $\log_{10}$(age). Our sample, which is restricted in \fe, places the rate of change of the [Th/Eu] PSR at $\simeq$0.03~dex per $\log_{10}$(age) for both the total and \rp-only abundances, but note that our study fits the trends to the linear age rather than the logarithm of the age. Our sample primarily falls within the \citetalias{Azhari2025} classification of ``old metal-rich,'' a delineation the authors use to refer to stars older than $\sim$2~Gyr with $\fe>-0.1$ in their sample, as, like us, their sample had no truly ``metal-poor'' stars. 
In addition, note that \citetalias{Azhari2025} does not remove the \sproc\ correction to Eu as we do in the present work.
Our value for the Th/Eu over log-age is more consistent with zero than that found by \citetalias{Azhari2025} and indicates that a) Eu is not particularly affected by its \sproc\ contribution, and b) there is relatively little evolution within this metallicity regime.
\citetalias{Azhari2025} found that in the old metal-rich regime, $[\text{Th/Eu}]_{\text{ZAMS}} = 0.29 \pm 0.03$ dex on average.
{We find that among the stars in our sample corresponding to the old metal-rich classification in \citetalias{Azhari2025}, the average ratio among thin-disk stars (42 stars, excluding HIP~064150) is $[\text{Th/Eu}_r]_\text{ZAMS} = 0.13\pm0.04$ dex and the average among thick-disk stars (four stars) is $[\text{Th/Eu}_r]_\text{ZAMS} = 0.20\pm0.04$ dex. The remaining stars (11 stars) in our sample fall under \citetalias{Azhari2025}'s ``young metal-rich'' classification ($\text{age}<2$~Gyr) and have an average PSR of $[\text{Th/Eu}_r]_{\text{ZAMS}} = 0.11\pm0.05$ dex ($0.12\pm0.03$ if the low-thorium star, HIP~101905 \citepalias{Botelho2019}, is excluded).}
{\citetalias{Azhari2025} found an average young metal-rich ratio of $\text{[Th/Eu]}=0.16\pm0.03$ dex, which is within $\sim$1$\sigma$ of our young metal-rich average.}
{The thick-disk average in our sample appears to be in $\sim$2-$\sigma$ agreement with \citetalias{Azhari2025}'s old metal-rich average. However, our old metal-rich thin-disk average is better reflected by \citetalias{Azhari2025}'s young metal-rich average, which may be a result of the combined effects of our removal of the \sproc\ contributions to Eu and the restricted range in metallicity in our sample.}

\begin{table}[]
\caption{Mean and standard deviation of the derived multi-event production ratios, $\log(\text{Th/X}_r)_{0}$, for the thin and thick disk populations used in this work.}
\label{tab:pr_mean_table}
\centering
\begin{tabular}{lccc}
\toprule 
X & Thin disk & Thick disk & \rp\ model$^a$\\
\midrule
Sr  & $-1.76 \pm 0.04$ & $-1.69 \pm 0.04$ &  -- \\
Y   & $-1.49 \pm 0.04$ & $-1.38 \pm 0.04$ &  -- \\
Zr  & $-1.71 \pm 0.04$ & $-1.64 \pm 0.03$ &  -- \\
Ba  & $-1.21 \pm 0.05$ & $-1.15 \pm 0.04$ &  -- \\
La  & $-0.35 \pm 0.05$ & $-0.32 \pm 0.05$ & $-0.60 \pm 0.13$ \\
Ce  & $-0.73 \pm 0.05$ & $-0.69 \pm 0.03$ & $-0.79 \pm 0.13$ \\
Pr  & $-0.35 \pm 0.05$ & $-0.32 \pm 0.05$ & $-0.30 \pm 0.12$ \\
Nd  & $-0.93 \pm 0.05$ & $-0.86 \pm 0.03$ & $-0.91 \pm 0.12$ \\
Sm  & $-0.63 \pm 0.04$ & $-0.58 \pm 0.04$ & $-0.61 \pm 0.12$ \\
Eu  & $-0.38 \pm 0.05$ & $-0.30 \pm 0.04$ & $-0.33 \pm 0.12$ \\
Gd  & $-0.82 \pm 0.05$ & $-0.77 \pm 0.03$ & $-0.81 \pm 0.12$ \\
Dy  & $-0.90 \pm 0.05$ & $-0.82 \pm 0.04$ & $-0.89 \pm 0.12$ \\
\hline 
\end{tabular}
\\
{\footnotesize $^{\text{a}}$ Values from \cite{Schatz2002}.}\\
\end{table}

\begin{figure}[thb!]
   \centering
   \includegraphics[width=0.95\columnwidth]{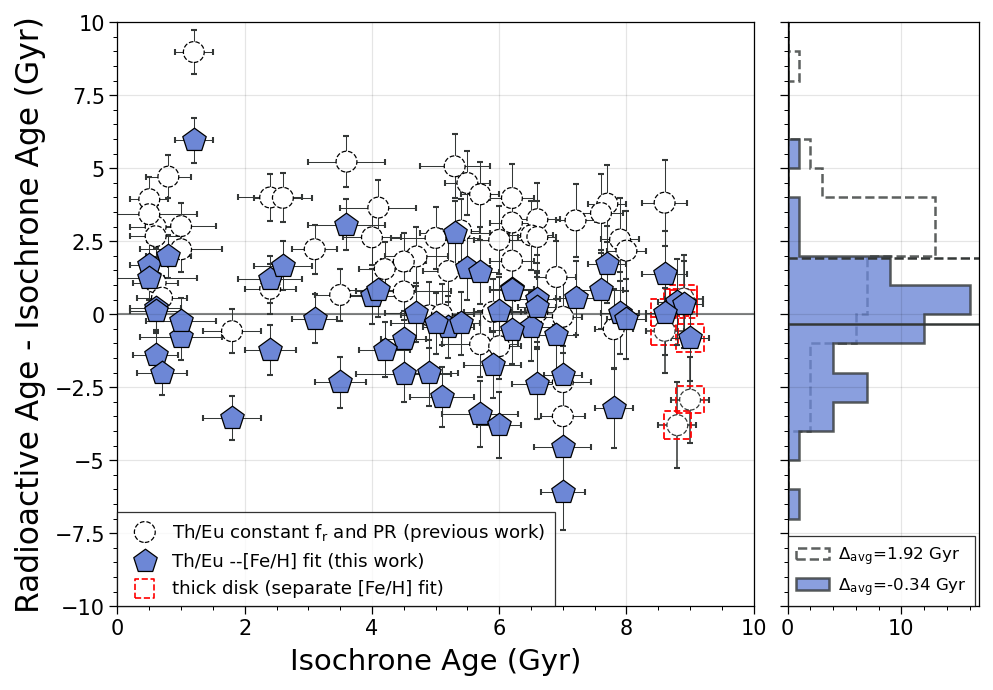}
   \caption{{Difference between the Th/Eu cosmochronometric ages and isochrone ages for two different methods of calculating the cosmochronometric age: using a constant \rf\ \citep[$f_r=0.97$;][]{Simmerer2004} and a constant PR \citep[$\text{PR}=-0.33$;][]{Schatz2002} for all stars (violet circles, dashed border) and using \frfe\ and \psfe\ rates calculated using the fit based on the \fe\ of the star (blue pentagons, solid border).}
   The histograms on the right-hand side of the plot shows the distribution of age differences for each case, where the dashed and solid lines denote the mean age difference ($\Delta_{\text{avg}}$) of the distribution of ages using the constant-$f_r$ and fitted-$f_r$ methods, respectively.
   }
\label{fig:agediff_hist}
\end{figure}

Because of the relatively flat PSR trends, we report the average PSRs for the thin disk and thick disk in Table \ref{tab:pr_mean_table} with the standard deviation of the sample as the uncertainty. Predictions from the \rp\ model reported in \cite{Schatz2002} for Ce, Pr, Nd, Sm, Eu, Gd, and Dy (reproduced in the ``\rp\ model'' column of their Table \ref{tab:pr_mean_table}) fall within $1\sigma$ of the average thin and thick-disk ratios we derive in this work.
This agreement is unsurprising considering the PRs derived by \citet{Schatz2002} were calibrated to the Sun.
La is the only element whose predicted PR from the \rp\ model and derived PSR are significantly inconsistent. The Th/La ratio we derive, however, is within $1\sigma$ of that of metal-poor star CS~31082-001 \citep{Cayrel2001,Schatz2002}, indicating that the processes that produced La in CS~31082-001 may be the same as those responsible for its production in the thin disk today. It also appears that \rp\ elements whose Solar \rp\ fractions are $\gtrsim 40\%$ (e.g., Pr and heavier) have PSRs which are sufficiently represented by the \rp\ model, while those which are lighter (La and Ce) diverge (Ce diverges to a lesser extent than La). Because our model accounts for only a two-component fit, it is possible that for these elements, an additional separate source is required to explain their total abundance in the disk.
Additionally, although Sr, Y, Zr, and Ba do not have an estimate from the \rp\ model in \citet{Schatz2002}, these elements are known to show diverging abundances among metal-poor stars {\citep[e.g.,][]{Aoki2013, Levine2026}}. Sr, Y, Zr, and Ba also have higher \sproc\ fractions than La and Ce, and we therefore expect that the thin-disk PSRs of these elements are likely to diverge as much or more than La and Ce from \rp\ models.

With the PSR fractions and rates, we can recompute the cosmochronometric (or radioactive) ages of the stars and compare again with the isochrone ages (see Section \ref{sec:sample}) based on our fits. This calculation allows us to check how well our method addresses the discrepancy between isochrone and cosmochronometric age.
The radioactive ages can be reconstructed using an expanded version of Equation \ref{eqn:radioactivedecay}:
\begin{equation}
    \label{eqn:absage}
    t = 46.7\,\text{Gyr} ~ \left[PR(a) - \log\epsilon(\text{Th/X})_*  - \log\epsilon(f_r(a){)}\right], 
\end{equation}
where $a$ is either the age or metallicity of the star and $f_r$ and $PR$ are the fitting functions for the \rf\ and PSR of a given element, X, using the values presented in Tables \ref{tab:fr_age} and \ref{tab:pr_age} (for age) or Tables \ref{tab:fr_feh} and \ref{tab:pr_feh} (for metallicity), evaluated at the star's age or metallicity. Equation \ref{eqn:absage} can use either the \frage\ and \psage\ fits, which assumes or requires an estimate of age and is therefore not particularly useful if obtaining an age is the goal, or the \frfe\ and \psfe\ fits, which can be evaluated without prior knowledge of a star's age. We ideally want our method to provide reasonable age predictions across the entire range of ages in our sample based on the \fe\ fits alone.

Recall that Figure \ref{fig:absage} showed the distribution of cosmochronometric ages for the sample when a constant PR and \rf\ are assumed for Eu and Nd. We now recalculate the cosmochronometric ages for Eu using Equation \ref{eqn:absage} and the \frfe\ and \psfe\ fits for Eu for all stars in the sample. Note that because we have separate fits for the thin and thick disk, we use their separate functions.
We then find the difference between the radioactive ages and isochrone ages for the sample.
{A perfect correction to the total abundances (i.e., complete removal of non-\rp\ contributions) should produce radioactive ages closer to the isochrone age than those obtained without the correction.}
{In addition, if the isochrone ages and radioactive aged were infinitely precise and accurate, the radioactive age should always be greater than the isochrone age to account for the time between \rp\ enrichment and star formation.}
The difference between the reconstructed ages and the isochrone ages using the Th/Eu PSR rates are plotted against isochrone age in {Figure \ref{fig:agediff_hist}};
{we show two different choices for calculating the age: first, using the Solar \rf\ for Eu \citep[97\%][]{Simmerer2004} and a constant Th/Eu PR (--0.33) for all stars (as was done in Figure \ref{fig:absage}), and second, using Equation \ref{eqn:absage} with the \fe\ fits for $f_{r,\text{Eu}}$ and the Th/Eu PSR. (This calculation can also be done using [Eu$_r$/Fe]--\fe\ rates instead of $f_r$ by modifying Equation \ref{eqn:absage}.)}
{The right-hand panel in Figure \ref{fig:agediff_hist} shows a histogram with the distribution of age differences for the ages found using constant \rf s and PRs (lavender, dashed line) and our method (blue, solid line).}
{The mean age difference ($\Delta_{\text{avg}}$) using our method is slightly below zero at --0.34~Gyr (median --0.15~Gyr), but closer to zero than the mean age difference obtained using a constant $f_r$ and PR (mean 1.92~Gyr, median 2.39~Gyr).
We note that while the \textit{mean} is below zero, the range [0, 1)~Gyr bin has the highest count (16 stars), with values ranging from 0.05 to 0.84~Gyr.
{This difference could be indicative of a sub-Gyr delay time between the last Th enrichment event and star formation, but no definitive conclusion can be drawn due to the large uncertainties propagated through the cosmochronometry method.} 
}

%% file: summary.tex
\section{Summary}
\label{sec:summary}

In this work, we introduce a method for determining the fraction of observationally derived \nc\ abundances that were produced by the \rp\ in Solar-twin disk stars, facilitating the direct comparison between the \rp\ abundances of disk stars and those in the MW stellar halo.
This method assumes the Solar \rp\ and \sproc\ patterns as a basis to find a best-fit approximation for the total \rp\ fraction for a sample of stars in the MW disk. We summarize our key findings below.

\begin{itemize}
  \item Our correction appears to work best for elements with higher \rp\ fractions, providing relatively robust estimates for multi-event \rp\ PRs for Sm, Eu, Gd, and Dy in the MW disk, as well as evolution rates relative to age and \fe.
   \item The \rp\ fraction of observed stellar abundances increases with age (decreases with time), implying that the rate of \rp\ production is being steadily outpaced by other \nc\ production pathways. 
   \item Based on the element-wise thin-disk $f_r=1.0$ intercepts for light and heavy elements, our correction appears to remove the \sproc\ pattern that would correspond with primarily \sproc\ contributions from steady sources (e.g., AGB stars), but not other sources, particularly at lower metallicities/earlier times.
   In addition, the \rp\ pattern itself may also be changing over time, as determined by the fact that we recover different rates for the enrichment of each element.
   \item The Th/X PSR evolution rates agree with zero within 1$\sigma$, implying steady-state Th/X production over the age and metallicity of our disk sample. As such, the mean values we report may be used in analyses which are not time-dependent or do not require high precision. However, the PSR rates may still have an impact on analyses that involve temporal or metallicity evolution, such as with the reconstruction of the stellar ages.
    \item {Our methodology demonstrates improved accuracy in estimating cosmochronometric ages from Th/Eu ratios in the MW disk, particularly with the ability to determine different \rp\ abundance \fe--rates for different stellar populations.
    Notably, our radioactive age estimates of the thick-disk stars in our sample are within 1~Gyr of their isochrone ages.
    An expanded sample covering a broader \fe\ range could provide further insight into constraining ages for metal-poor stars in other MW populations.}
\end{itemize}

Overall, we find that our method for obtaining ``pure'' \rp\ abundances in MW disk stars provides an initial foundation for future comparative studies into the evolution of \rp\ production in the present-day MW disk and the early universe.
Future work addressing a broader sample over an expanded \fe\ range would provide valuable insight into the reliability of this method at lower metallicities and different populations as well as the robustness of comparisons between different metallicity regimes.

%% file: appendix.tex
\appendix

\section{Abundance Patterns}
\label{sec:pattern}

\begin{figure}[th!]
   \centering
\includegraphics[width=.45\columnwidth]{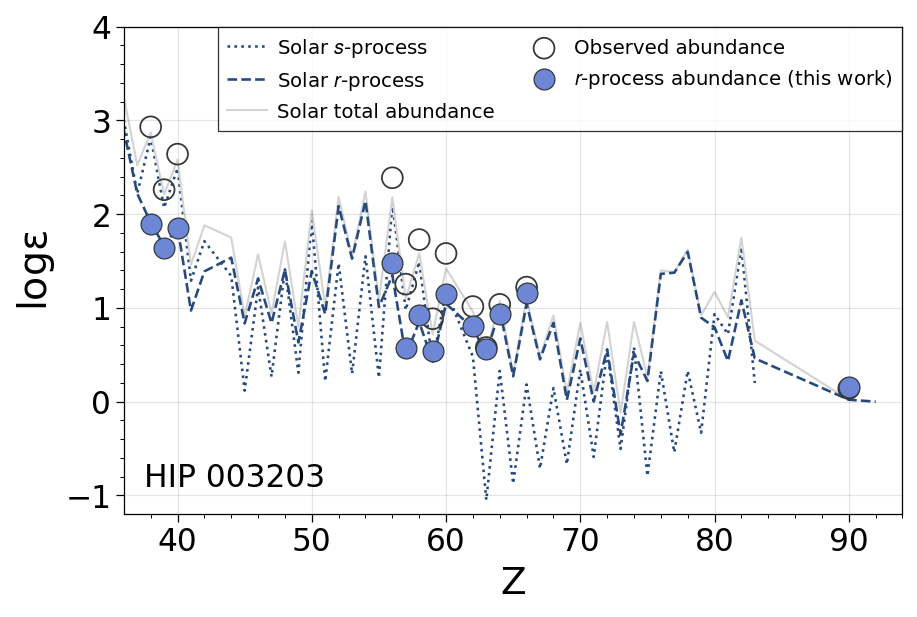}\hfil
   \includegraphics[width=.45\columnwidth]{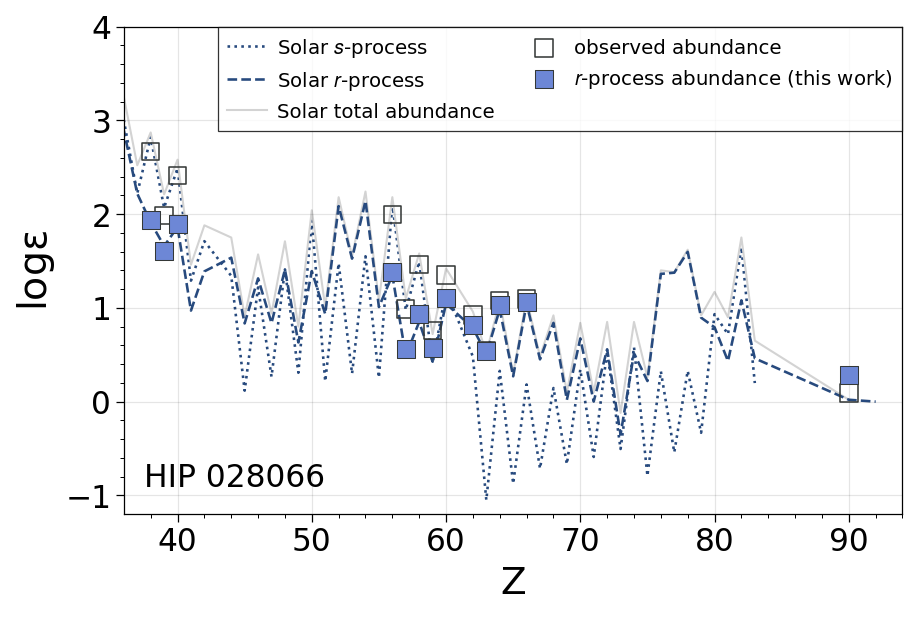}
   \caption{{\textit{Left:} The observed (open markers) and corrected (filled markers) abundances of 12 stable \nc\ elements and Th for HIP~003203, a thin-disk star whose isochrone age is estimated to be $<1$~Gyr old. The stable elements are corrected to reflect only the \rp\ contribution while Th is corrected for radioactive decay. Note that the markers for the observed Eu and Th are mostly covered by the markers for the corrected abundances. The Solar total (grey solid line), \sproc\ (navy dotted line), and \rp\ (navy dashed line) abundance patterns are shown for comparison.
   \textit{Right:} The observed (black diamonds) and corrected (white sqaures with red border) abundances of 12 stable \nc\ elements and thorium for HIP~028066, a thick-disk star that is $\sim9$~Gyr old. Again, the Solar total (solid grey line), \sproc\ (navy dotted line), and \rp\ (navy dashed line) patterns are shown for comparison.
   }}
   \label{fig:pattern}
\end{figure}

{Here we present the comparison between the abundance pattern of two representative stars (one thin-disk star and one thick-disk star) from before our correction to remove \nc\ contributions from non-\rp\ channels is applied, and the \rp\ abundance pattern following the correction (see Section \ref{sec:methods}).}
{Figure \ref{fig:pattern} shows the observed \nc\ abundance pattern the two stars for the 13 \nc\ elements we examine in our work.
The total observed abundance patterns are shown in the left-hand panel, where the abundances largely follow the observed total Solar abundance pattern.
Following our correction (right-hand panel), the abundances reflect the portion of the total abundances that came from the \rp, and now closely follows the Solar \rp\ abundance pattern.}

\section{Model Uncertainties}
\label{sec:discussion/uncertainty}

In this work, we derive values for the total \rp\ fraction ($f_r$), the elemental \rp\ fractions ($f_{\text{X},r}$), the elemental \rp\ abundances ([X/H]$_r$), and the \rp\ PSR ([Th/X$_r$]$_0$) for all stars in the sample. We then determine the rates at which these values evolve with time and metallicity using the isochrone ages and the \fe\ abundances of the stars in the sample, respectively.
The method we use to determine $f_r$ relies on observational input as well as a theoretical model which is subject to several assumptions.
We have accounted for statistical uncertainty by propagating the observational uncertainties stemming from the elemental abundances and ages (see Section \ref{sec:statisticaluncertainty}). Here, we describe and address the systematic uncertainties in the model.

The primary sources of systematic uncertainty in this analysis are uncertainties due to the fitting method in Section \ref{sec:methods}, specifically how uncertainty in the form of $\delta_{\text{X}}$ (see Section \ref{sec:fractions_elemental}) propagates into the \rp\ fractions and subsequent analysis.
Recall that the optimization routine we use does not minimize the residual per element, but rather the \textit{total} log residual (see Equations \ref{eqn:residual} and \ref{eqn:delta}), and there will therefore be per-element differences for each star between the observationally derived and reconstructed model abundances (see Equations \ref{eqn:elemental_delta}--\ref{eqn:new-elemental-delta}). These per-element differences, or elemental residuals, would exist regardless of minimization routine in any instance in which a star's abundance pattern cannot be exactly described by the Solar \rp\ and \sproc\ patterns. Due to either observational uncertainties or intrinsic abundance scatter, none of the elemental abundances of the stars in our sample can be entirely described by this two-component model.

To find the uncertainty on the fractions due to these elemental residuals, we find the range of values for the correction factor based on how we distribute the total $\delta_\text{X}$ (see Equations \ref{eqn:elemental_delta} and \ref{eqn:elemental_delta_components}).
Equation \ref{eqn:delta_frac_coherent} applies the $\delta_\text{X}$ correction factor to the \emph{r} and \emph{s} component proportionally. 
Instead, we can choose $\delta_{\text{X},r}$ to be anywhere between 0 and $\delta_\text{X}/10^{\text{[X/H]}_{\odot,r}}$, respectively corresponding to a constant \rp\ pattern in which the $\delta_\text{X}$ correction is applied completely to the \sproc\ contribution of the model abundance, or a constant \sproc\ pattern in which the correction results in a variation to the \rp.

However, this process is deceptive; mathematically, $\delta_\text{X}$ is allowed to be below 0 in the method described in Section \ref{sec:fractions_elemental}. A value of $\delta_{\text{X},r}$ ($\delta_{\text{X},s}$) that is more negative than $x$ ($y$) is positive would result in a non-physical solution of subtracting an \rp\ (\sproc) component in order to fit the data.
We therefore re-derive the total \rp\ fractions using the same minimization function and routines as in Section \ref{sec:methods}, while imposing the additional constraint that the model abundances cannot exceed the observed abundance at any element.
The remaining differences are therefore always positive and can be added as element-wise corrections to the model fit, though the total sum-squared residual $R$ is in general much larger with this added constraint to the minimization routine than without it.
Adding the differences in this manner allows us to find upper and lower bounds on elemental-wise fractions that fall within $0\leq f_r\leq1$, which is particularly important for elements like Eu, whose maximum fraction based on the difference can otherwise be unphysical (e.g., $f_{r,\text{max}}>1$).
Under this adjusted minimization, we can vary $\delta_{\text{X},r}$ or $\delta_{\text{X},s}$ with no fear of negatives.

\begin{figure*}[t!]
   \centering
   \includegraphics[width=0.32\textwidth]{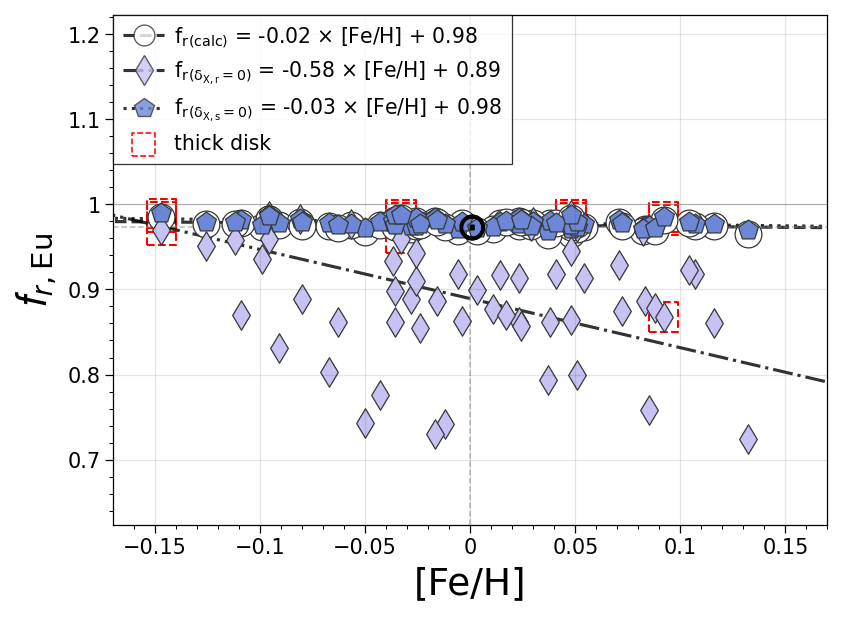}
   \includegraphics[width=0.32\textwidth]{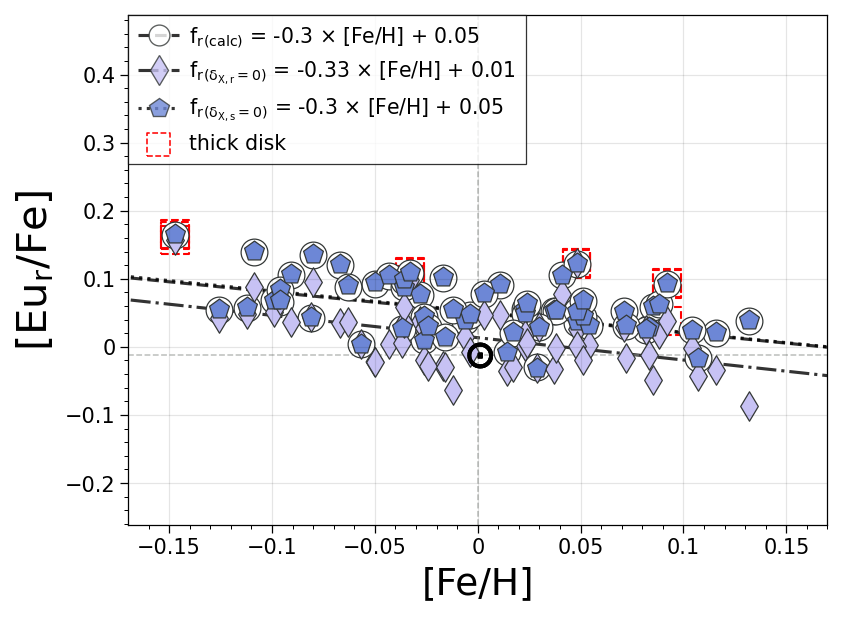}
   \includegraphics[width=0.32\textwidth]{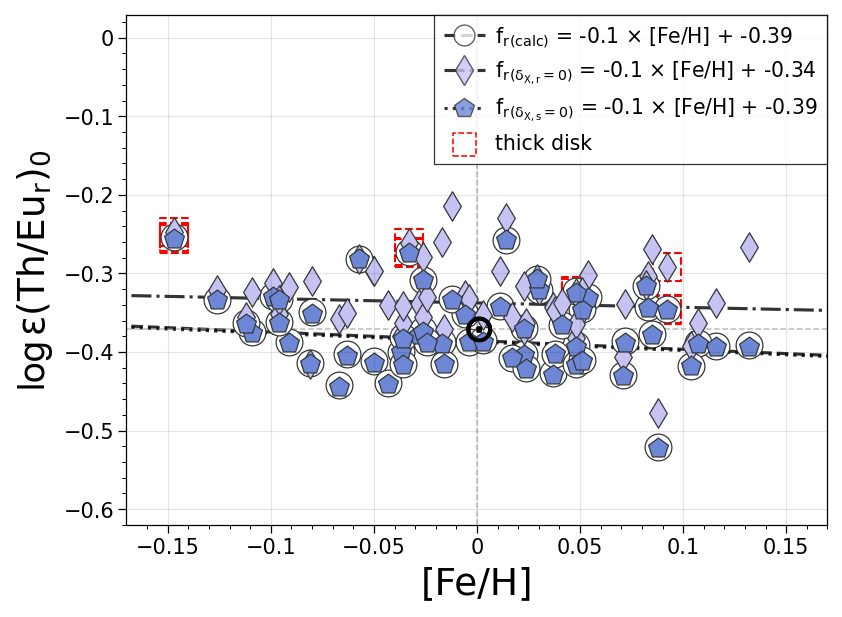}
   \vspace{-2mm}
   \caption{\textit{Left:} calculated minimum and maximum \rf s for Eu based on the systematic uncertainty as calculated in Section \ref{sec:discussion/uncertainty}, in which an adjustment, $\delta_\text{X}$, can be applied to either the \rp\ or \sproc\ component of the model. The minimum \rf, violet diamonds, correspond to $\delta_{\text{X},r}=0$ (constant \sproc\ pattern) while the maximum \rf, blue pentagons, corresponds to $\delta_{\text{X},s}=0$ (constant \rp\ pattern). White circles, mostly overlapped by the blue pentagons, denote the original calculation in which $\delta_\text{X}$ is proportionally distributed between the \textit{r-} and \sproc\ components of the model.
   \textit{Middle:} \rp\ abundances of Eu as propagated from $f_r$, $f_{r (\delta_{\text{X},r}=0)}$ ($f_{r,\text{min}}$) and $f_{r(\delta_{\text X,s}=0)}$ ($f_{r,\text{max}}$).
   \textit{Right:} Th/Eu PSRs as determined from each of the fractions. We note that although the fractions exhibit rather large scatter for Eu in the case of a constant \sproc\ pattern, the rates for the PSRs are within $1\sigma$ of one another.
   }
   \label{fig:frEu_age}
\end{figure*}

With the assumption of \rp\ universality, we first choose $\delta_{\text{X},r}=0$, thereby assigning the residual to be completely absorbed by the \sproc\  
(i.e., $\delta_{\text{X},s} = \delta_\text{X}/10^{[\text{X/H}]_{\odot,s}}$) and solve for a new value of $f_r$. This new $f_r$ minimizes the element-wise \rf s, $f_{r,\text{min}}$.
The $f_{r,\text{min}}$--age slopes differ by element, as the element-wise fractions must vary based on what percent of an element's total abundance is needed to accommodate constant \rp\ pattern, and the total abundance rates vary by element.
The lavender diamonds in the left panel of Figure~\ref{fig:frEu_age} show the new values of $f_{r,\text{Eu}}$ as a function of metallicity when choosing $\delta_{\text{X},r}=0$. These values are compared to the original method (white circles) in which $\delta_{\text{X},r}$ was distributed between the \rp\ and \sproc\ patterns proportionally.
The variation in the $f_{r,\text{min}}$--age slopes evens out when propagated to [X$_r$/Fe], yielding [X$_r$/Fe]$_{\text{min}}$, where the \xrfeage\ slopes for all elements
agree with a rate of $-0.001$, within an uncertainty about $\pm0.002$.
The \xrfefe\ rates for all elements, including Eu, are about $-0.34\pm0.07$.
The new [Eu$_r$/Fe]--[Fe/H] rates are shown for the $f_{r,\text{min}}$ case alongside the original and the $f_{r,\text{min}}$ case in Figure~\ref{fig:frEu_age} (middle plot).
This consistency implies that the \rf s of all elements evolve at the same rate and therefore that the \rp\ pattern does not evolve in time when $f_{r,\text{min}}$ is assumed.
This result is to be expected in the $\delta_{\text{X},r}=0$ case, since this constraint defines the \rp\ pattern to be constant. 
Although there is significant scatter in $f_{\text{Eu},r}$, this scatter is reduced 
when propagated to [Eu$_r$/Fe].
Finally, the right panel of Figure \ref{fig:frEu_age} shows the $\log\epsilon(\text{Th}/\text{Eu}_r)_0$ evolution over metallicity for the $f_{r,\text{min}}$ ($\delta_{\text{X},r}$) case.
Like with $f_{r,\text{X}}$ and [X$_r$/Fe], the \psfe\ rates for this case are now $1\sigma$ consistent with zero for \emph{all} elements, whereas previously this consistency did not hold for Ba, Nd, and Eu.
The middle panel of Figure~\ref{fig:agediff_hist} shows the age difference distribution for the constant \rp\ pattern case.
We find that with a mean age difference of $\Delta_{\text{avg}}=-0.06~\text{Gyr}$, the age difference distribution for the constant \rp\ pattern has a closer mean difference to zero when compared to the case with $\delta_\text{X}$ proportionally split, as well as a narrower distribution. 
Once again, although the mean is negative, the $[0,1)$~Gyr bin has the highest concentration of stars ($\sim$28\%). 
While the bin with the highest count and the number of stars in that bin are the same as the proportionally split case, the same stars are not necessarily in each bin.
In addition, there are 32 stars with positive age differences for the $f_{r,\text{min}}$ case, as opposed to 28 in the original (proportional-split) method.

On the other hand, we can instead choose to apply the full correction to the \rp\ component by setting $\delta_{\text{X},r} = \delta_\text{X}/10^{[\text{X/H}]_{\odot,r}}$ ($\delta_{\text{X},s}=0$), which enforces a constant \sproc\ pattern and corresponds to a maximum elemental \rf, $f_{r,\text{max}}$.
In this case, we would expect the \rp\ fraction and abundance rates to vary between elements as the \rf\ is no longer being held constant and the per-element adjustment will affect each element differently. We would expect that elements with the highest \sproc\ contributions to be most affected as even minor adjustments could significantly affect the lower {\rf s}.
Figure \ref{fig:frEu_age} shows the \rf\ for Eu when $\delta_{\text{X},r}$ is maximized (i.e., $\delta_{\text{X},s}=0$) in blue pentagons.
We find that the $f_{r,\text{max}}$--age rates are different on an element-wise basis but are within $1\sigma$ of the unadjusted fractions for most elements, the exceptions being Sr ($0.012\pm0.002$), Zr ($0.017\pm0.003$), Ba ($-0.003\pm0.004$), and Ce ($0.015\pm0.004$), with Ba having by far the most drastic difference (originally $0.008\pm0.001$).
Note that these four elements have the lowest Solar \rf s ($f_{\odot,r}<0.20$), and thus applying $\delta_{\text{X}}$ entirely to the \rp\ component has an outsized impact on these elements.
Despite the differences in \fxrfe\ for these elements, the new \xrfefe\ rates for nearly all elements evolve within $\sim$1$\sigma$ of their original rate.
The only exception to this consistency is Ba, for which the $f_{r,\text{max}}$ rate significantly diverges ($-0.031\pm0.008$, originally $-0.007\pm0.002$).
Notably, the $[\text X_r/\text{Fe}]_{\text{max}}$--age rates for Ce, Eu, and Dy are identical to their original rates.
The middle panel of Figure \ref{fig:frEu_age} shows the \xrfefe\ evolution for Eu as an example compared to both the original (white circles) and $\delta_{\text{X},r} = 0$ (lavender diamonds) cases.
Propagating the $f_{r,\text{max}}$ to the PSRs (Figure \ref{fig:frEu_age}, right panel), the rates we find are the same as their unadjusted counterparts for Y, Sm, Eu, and Gd, meaning that even with the full correction going to the \rp, the rates are unaffected. The rates for Zr ($-0.012\pm0.004$), Ba ($0.040\pm0.007$), and Nd ($0.016\pm0.005$) significantly diverge while the rates for the remaining elements (Sr, La, Ce, Pr, Dy) are within $1.5\sigma$ of their original values.
We also note that Ba exhibits exaggerated non-linearity in its $f_r$, $[\text{Ba}_r/\text{Fe}]$, and PSR distributions relative to age and enhanced scatter in distributions relative to \fe, and the linear function provides a poor fit.
This non-linear behavior is similar to what is seen in Eu \rf\ distributions for the $f_{r,\text{min}}$ case, and may be a manifestation of the strong preference of a particular production pathway 
(e.g., the \rp\ in the case of Eu and \sproc\ in the case of Ba), though Ba carries the non-linearity into the abundances and PSRs while Eu does not.
With new PSRs, we can again test the effect on the recalculated ages using the cosmochronometry equations.
The bottom panel of Figure \ref{fig:agediff_hist} shows the age-difference distribution for Eu in the case of the constant \sproc\ pattern ($\delta_{\text{X},s}=0$). The distribution is similar to the proportionally split case (which uses $f_r$), with a mean of $-0.35~\text{Gyr}$. As with the other two cases, the largest concentration of our stars is within the $[0,1)$~Gyr bin (16 stars).

Ultimately, our goal is to obtain empirical PR values from observational data while minimizing uncertainties and residuals. Based on the systematics we analyze above, the age-rates for the PSR are minimally affected by our model uncertainties for almost all elements. The rates obtained by enforcing either a completely constant \rp\ pattern or a completely constant \sproc\ pattern are consistent with the original \psage\ rates for the majority of the elements, with the exception of Zr, Ba, and Nd.
The \psfe\ rates, however, are only consistent across $f_r$, $f_{r,\text{min}}$, and $f_{r,\text{max}}$ for Sm, Eu, Gd, and Dy, the elements with the highest \rf s in our sample, and Ba, though we note that Ba has high scatter in its \psfe\ distribution for $f_{r,\text{max}}$.
While the reconstructed ages show the narrowest distribution for the $\delta_{\text{X},r}=0$ case---implying a better correction for that case---the rates we derived for the \rf s, [X$_{r}$/Fe], and PSRs over [Fe/H] using our original method are only minimally affected.

\clearpage
\newpage

\section{Full Figures and Additional Tables}
\label{sec:fullfigures}

\begin{figure}[ht!]
   \centering
   \includegraphics[width=0.96\textwidth]{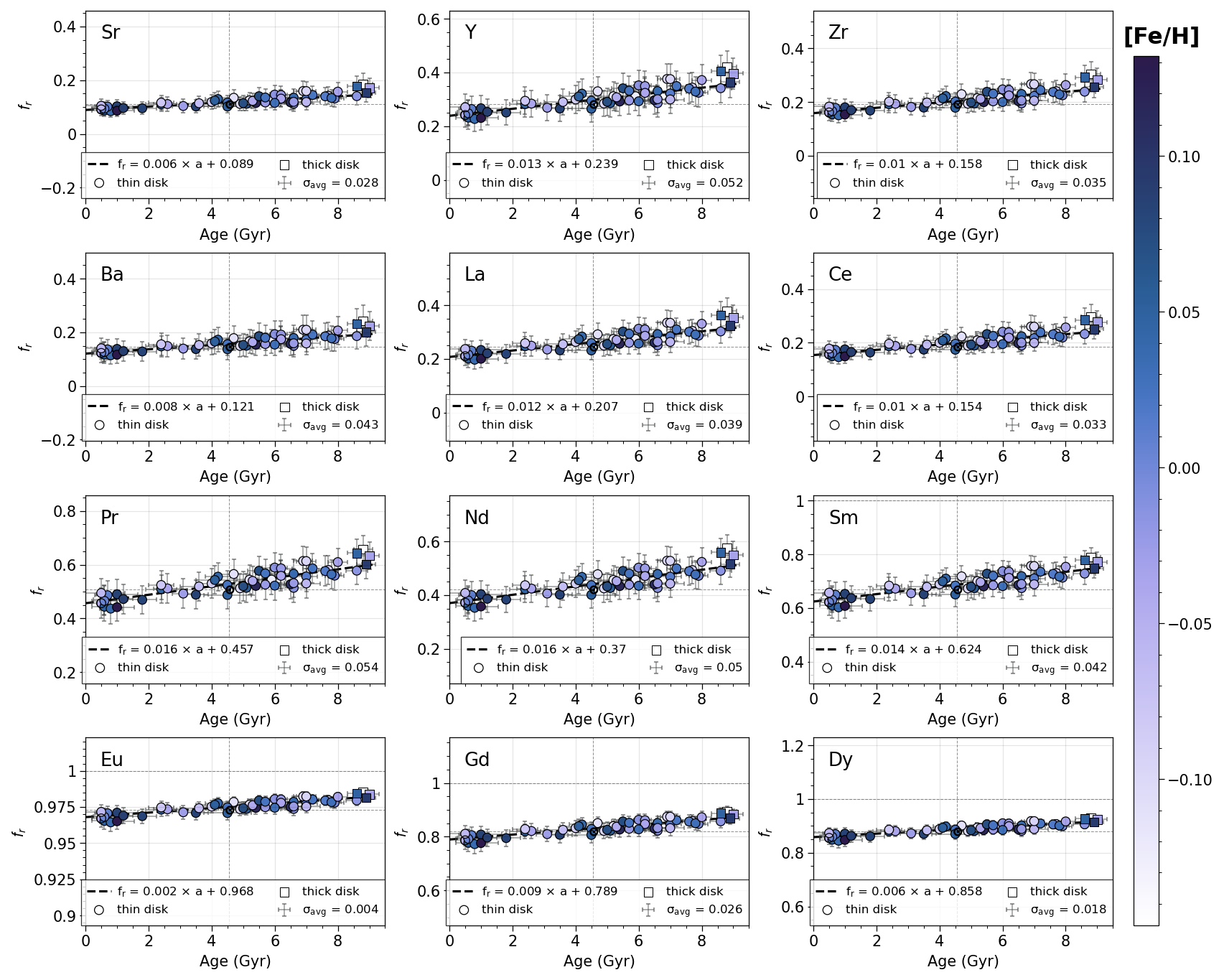}
   \caption{Correlation of \rp\ fractions with isochrone age for the 12 neutron-capture elements in our sample, colored by metallicity. Only the thin-disk stars are used to determine the ODR fit (dashed line), and the error bars along $f_r$ reflect the uncertainty from the Monte--Carlo propagation of the observational uncertainty. {The average $f_r$ uncertainty, $\sigma_{avg}$, is shown.}
   }
   \label{fig:rfage_all}
\end{figure}

\begin{figure}[t!]
   \centering
   \includegraphics[width=0.96\textwidth]{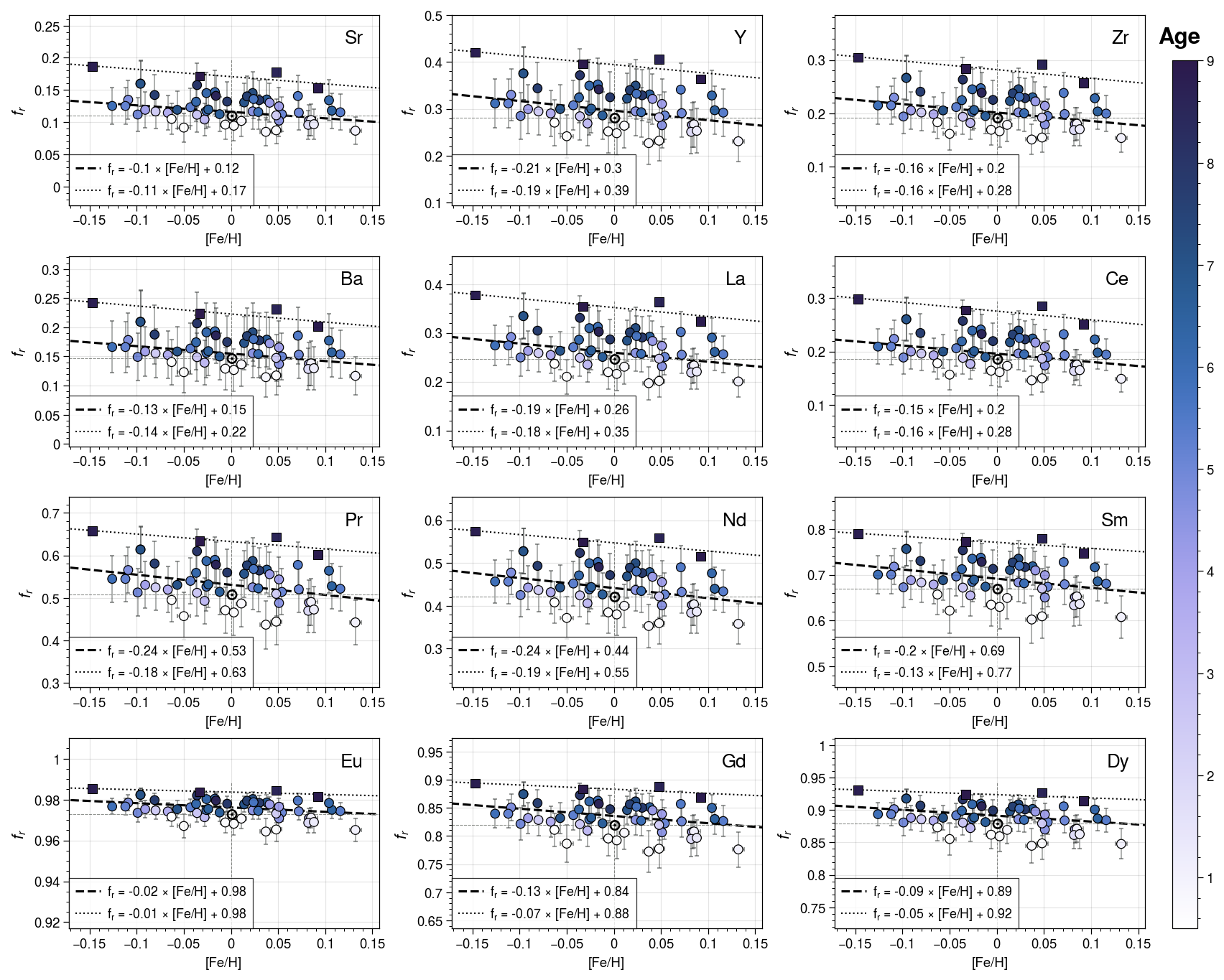}
   \caption{Correlation of \rp\ fraction with metallicity for the 12 neutron-capture elements in our sample, colored by age. ODR fits are shown for the thin and thick-disk populations separately.}
   \label{fig:rfFe_all}
\end{figure}

\begin{figure}[t!]
   \centering
   \includegraphics[width=0.96\textwidth]{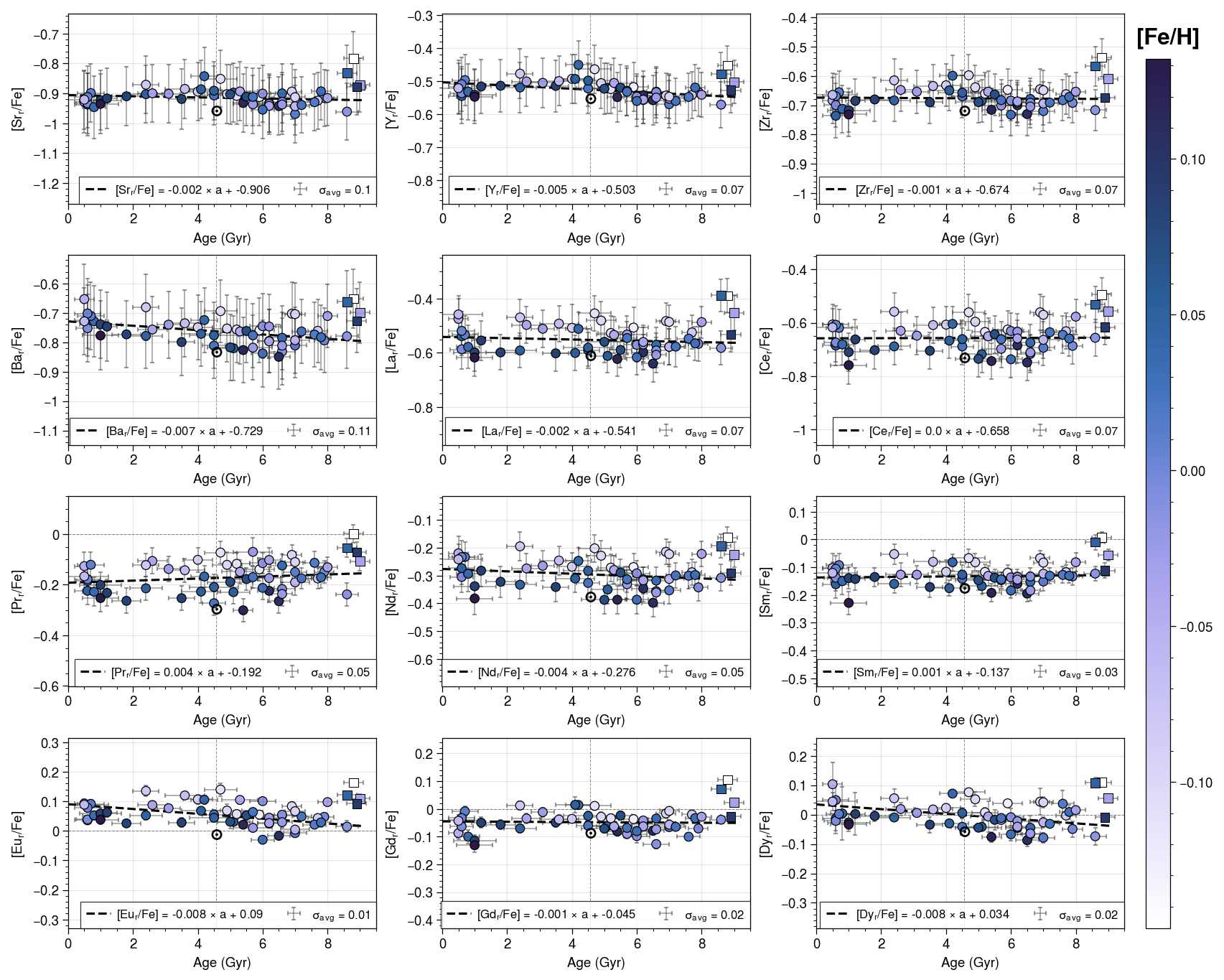}
   \caption{ The \rp\ abundance ratios and rates for the 12 neutron-capture elements in our sample, colored by \fe.  Circular markers indicate thin-disk stars while squares indicate thick-disk stars. Here, the Solar symbol, $\odot$, denotes the \rp\ abundance of the sun, $[\text{X}_r/\text{Fe}]_\odot$, as found using our method. The average [X/Fe]$_r$ uncertainty, $\sigma_{avg}$, is also shown in each subplot.}
   \label{fig:abd_age_all}
\end{figure}

\begin{figure}[t!]
   \centering
   \includegraphics[width=0.96\textwidth]{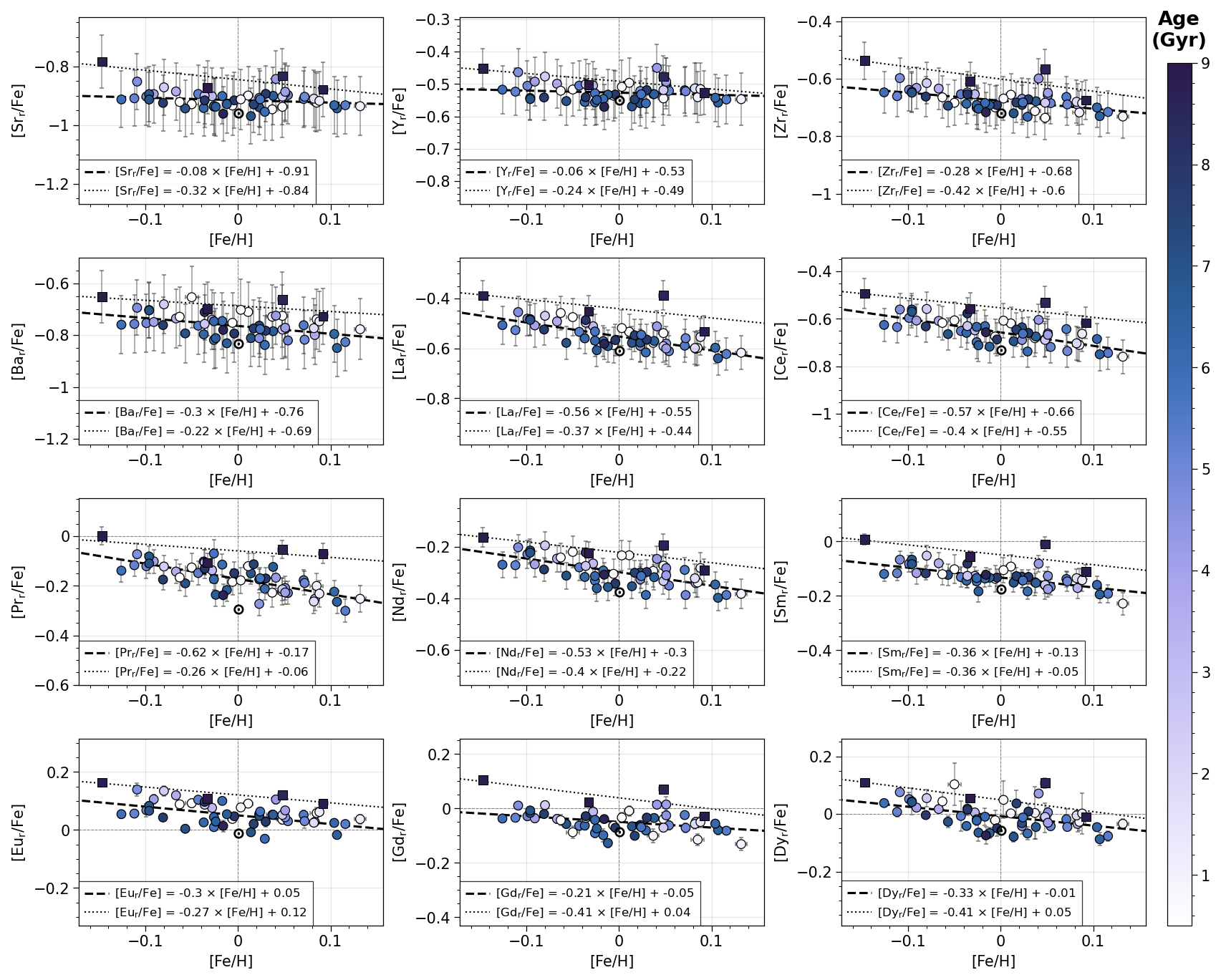}
   \caption{
   The \rp\ abundance ratios and rates for the 12 neutron-capture elements in our sample, relative to \fe\ and colored by isochrone age. Both the ODR fits to the thin and thick-star stars are shown.  The Solar symbol denotes the Solar \rp\ abundance for a given element, $[\text{X}_r/\text{Fe}]_\odot$, as calculated using our method.}
   \label{fig:abd_Fe_all}
\end{figure}

\begin{figure}[t!]
   \centering
   \includegraphics[width=0.96\textwidth]{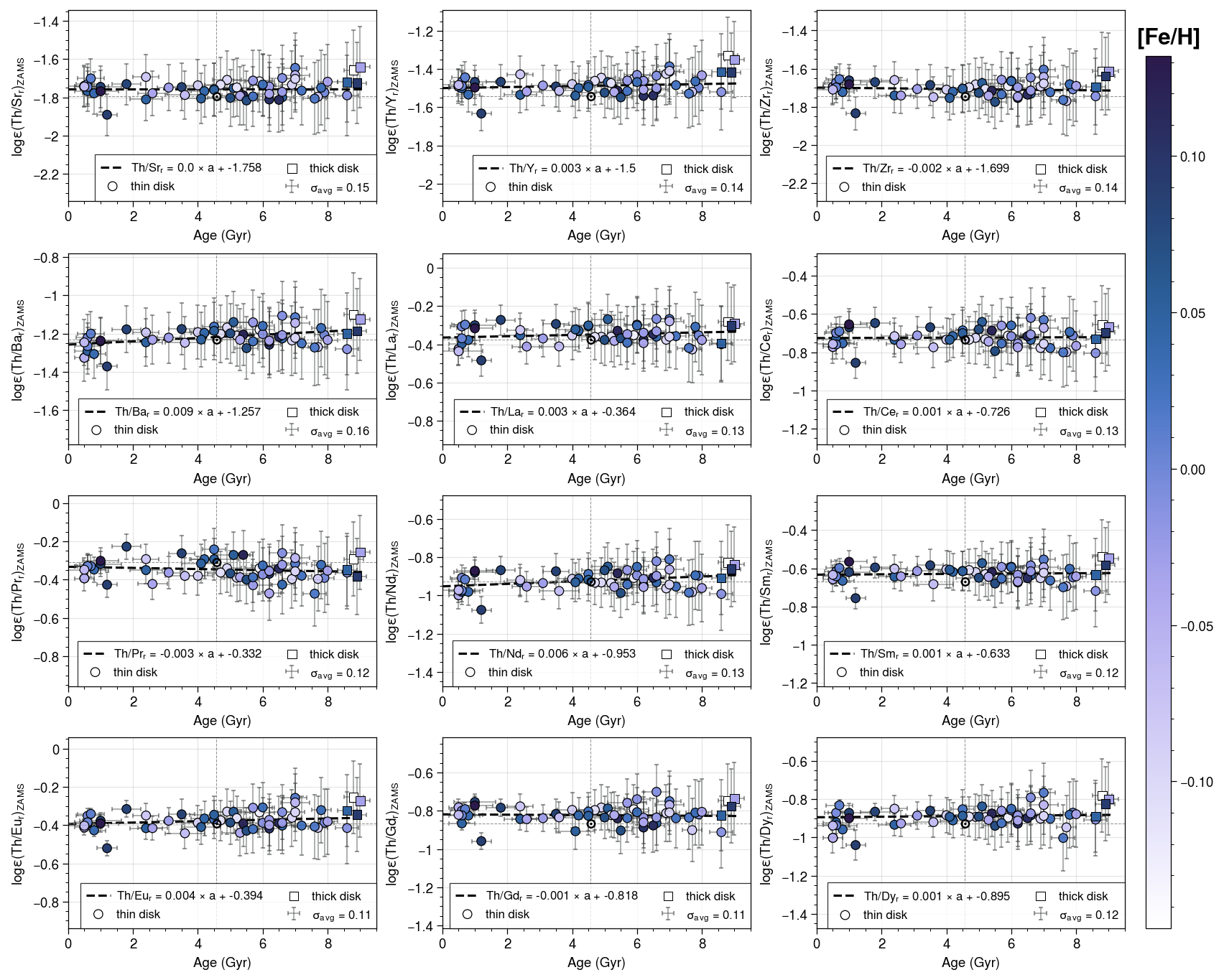}
   \caption{PSRs for all 12 neutron-capture elements in our sample plotted against stellar age. All subplots span a $y$-axis range of 1.0~dex.
   {The Solar symbol and the corresponding grey dashed lines denote our PSR measurement for the Sun.}
    Large uncertainties for older stars are a direct consequence of the large proportionality constant in the cosmochronometry equations (e.g., Equation \ref{eqn:absage}). {The average $\log$(Th/X$_r$)$_{ZAMS}$ uncertainty for the sample, $\sigma_{avg}$, is shown.}
    }
   \label{fig:pr_age_all}
\end{figure}

\begin{figure}[t!]
   \centering
   \includegraphics[width=0.96\textwidth]{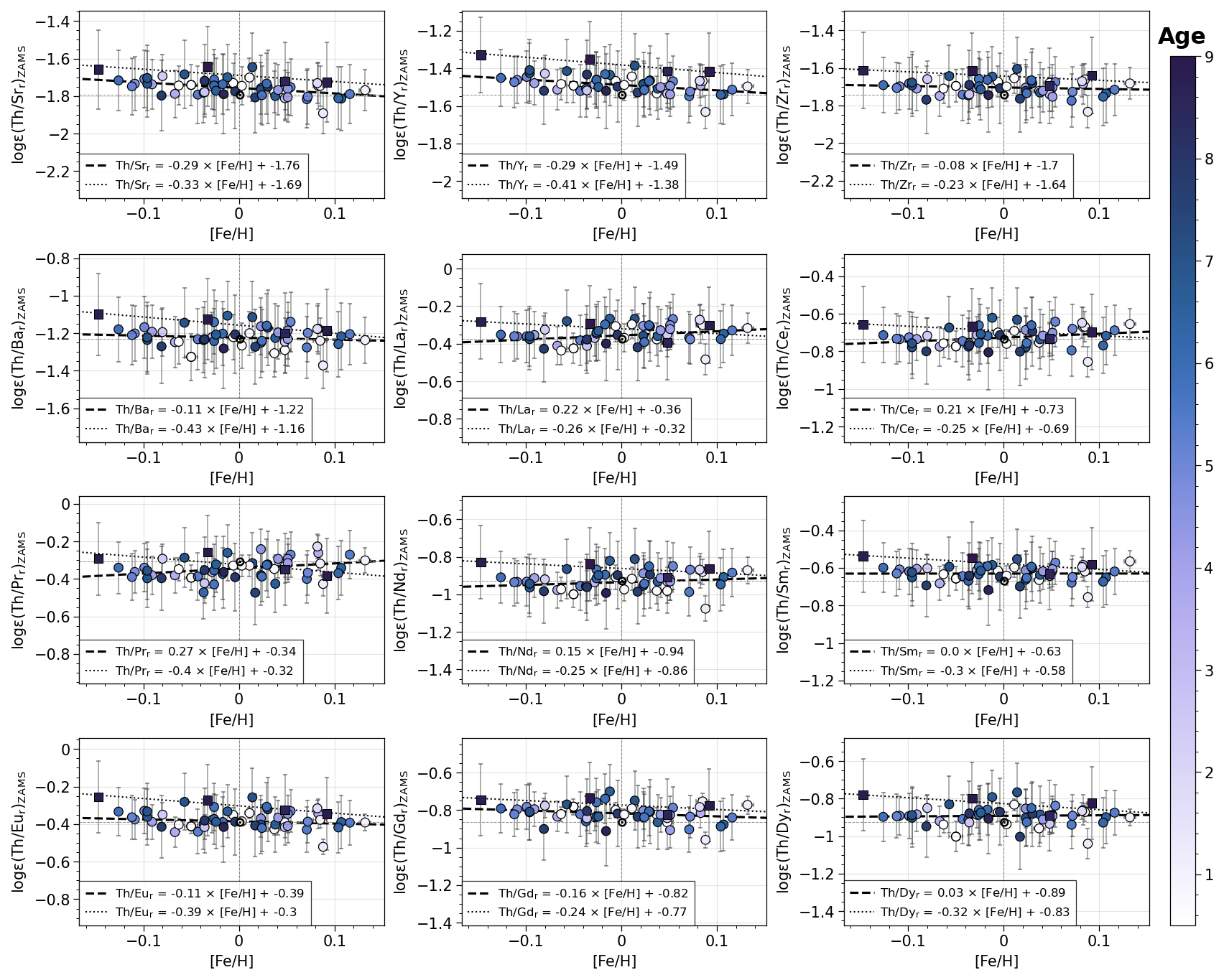}
   \caption{PSRs plotted against \fe\ for the thin and thick disk, colored by age. All subplots span a $y$-axis range of 1.0~dex, and thin-disk and thick-disk stars are fitted with ODR separately.
      {The Solar symbol and the corresponding grey dashed lines denote our PSR measurements for the Sun.}
}
   \label{fig:pr_Fe_all}
\end{figure}

{Here, we supply the extended versions of Figures \ref{fig:fr}--\ref{fig:pr}, where we plot the element-wise \rf s (Section \ref{sec:elementalfractions}), \rp\ abundances (Section \ref{sec:abundances}), and PSRs (Section \ref{sec:prestellar_ratio}) by age and metallicity. The corresponding tables which are not provided in the main text are likewise provided here. Line fits and parameters are determined using an ODR fitting method, as described in Section \ref{sec:odr}. For plots against metallicity, separate thin- and thick-disk fits are employed.

Figure \ref{fig:rfage_all} shows the \rp\ fraction by element for the 12 \nc\ elements (Th is not included, since its observed abundance can be fully ascribed to the \rp) by age and colored by metallicity. Similarly, Figure \ref{fig:rfFe_all} shows the \rf\ by metallicity, colored by age. The fitted line parameters for the \rf\ plots are provided in Tables \ref{tab:fr_age} and \ref{tab:fr_feh} of the main text.
Figure \ref{fig:abd_age_all} shows the \rp\ abundances as determined using our method (see Section \ref{sec:abundances}) plotted against age, while Figure \ref{fig:abd_Fe_all} shows the \rp\ abundances by metallicity. The fit parameters are presented in Tables \ref{tab:rabd_age} and \ref{tab:rabd_feh}.
Figure \ref{fig:pr_age_all} shows the PSRs plotted against age, colored by metallicity, and Figure \ref{fig:pr_Fe_all} shows the PSRs by metallicity, colored by age. The corresponding fit parameters can be found in Tables \ref{tab:pr_age} and \ref{tab:pr_feh}.}

\clearpage
\newpage

    \input{Tables/XFe_age.tex}


\clearpage
\newpage

    \input{Tables/XFe_feh.tex}


\clearpage
\newpage

    \input{Tables/ThX_age.tex}

    \input{Tables/ThX_feh.tex}

%% file: Tables/XFe_age.tex
\begin{table}[htbp!]
\caption{Slopes and intercepts from the ODR fits for [X/Fe]$_r$ with age. Only thin-disk stars were included in the fit.}
\label{tab:rabd_age}
\centering
\begin{tabular}{l cc}
\hline\hline
X & slope (dex Gyr$^{-1}$) & intercept (dex) \\
\hline
Sr & $-0.002\pm 0.001$ & $0.05\pm 0.01$ \\
Y  & $-0.005\pm 0.001$ & $0.05\pm 0.01$ \\
Zr & $\phantom{-}0.000\pm 0.002$      & $0.04\pm 0.01$ \\
Ba & $-0.007\pm 0.002$ & $0.10\pm 0.01$  \\
La & $-0.003\pm 0.003$ & $0.07\pm 0.01$ \\
Ce & $\phantom{-}0.000\pm 0.003$      & $0.07\pm 0.02$ \\
Pr & $\phantom{-}0.004\pm 0.003$  & $0.10\pm 0.02$  \\
Nd & $-0.005\pm 0.003$ & $0.10\pm 0.02$  \\
Sm & $\phantom{-}0.001\pm 0.002$  & $0.04\pm 0.01$ \\
Eu & $-0.005\pm 0.002$ & $0.09\pm 0.01$ \\
Gd & $\phantom{-}0.000\pm 0.002$      & $0.04\pm 0.01$ \\
Dy & $-0.006\pm 0.002$ & $0.07\pm 0.01$ \\

\hline
\end{tabular}
\end{table}

%% file: Tables/XFe_feh.tex
\begin{table*}[h!]
\caption{Slopes and intercepts from the ODR fits for [X$_r$/Fe] with \fe.
We report the fits for the thin and thick-disk stars separately.}
\label{tab:rabd_feh}
\centering
\begin{tabular}{l cc cc}
\hline\hline
X & \multicolumn{2}{c}{Thin disk} & \multicolumn{2}{c}{Thick disk} \\
    & slope & intercept (dex) & slope & intercept (dex) \\
\hline
Sr & $-0.08\pm0.05$ & $-0.915\pm0.003$ & $-0.32\pm0.20$  & $-0.84\pm0.02$ \\
Y  & $-0.06\pm0.05$ & $-0.527\pm0.004$ & $-0.24\pm0.13$ & $-0.49\pm0.01$ \\
Zr & $-0.28\pm0.06$ & $-0.676\pm0.004$ & $-0.42\pm0.26$ & $-0.60\pm0.02$  \\
Ba & $-0.30\pm0.08$  & $-0.764\pm0.005$ & $-0.22\pm0.17$ & $-0.69\pm0.02$ \\
La & $-0.56\pm0.07$ & $-0.552\pm0.004$ & $-0.37\pm0.37$ & $-0.44\pm0.03$ \\
Ce & $-0.57\pm0.07$ & $-0.657\pm0.005$ & $-0.40\pm0.20$   & $-0.55\pm0.02$ \\
Pr & $-0.62\pm0.08$ & $-0.173\pm0.005$ & $-0.26\pm0.25$ & $-0.06\pm0.02$ \\
Nd & $-0.53\pm0.08$ & $-0.298\pm0.005$ & $-0.40\pm0.22$  & $-0.22\pm0.02$ \\
Sm & $-0.36\pm0.05$ & $-0.133\pm0.003$ & $-0.36\pm0.22$ & $-0.05\pm0.02$ \\
Eu & $-0.30\pm0.07$  & $\phantom{-}0.050\pm0.004$   & $-0.27\pm0.07$ & $\phantom{-}0.12\pm0.01$  \\
Gd & $-0.21\pm0.06$ & $-0.049\pm0.004$ & $-0.41\pm0.25$ & $\phantom{-}0.04\pm0.02$  \\
Dy & $-0.33\pm0.07$ & $-0.007\pm0.005$ & $-0.41\pm0.20$  & $\phantom{-}0.05\pm0.02$  \\
\hline
\end{tabular}
\end{table*}

%% file: Tables/ThX_age.tex
\begin{table}[htbp!]
\caption{Slopes and intercepts from the ODR fits for $\log\epsilon$(Th/X$_r$)$_{\text{ZAMS}}$ with age. Only thin-disk stars were included in the fit.}
\label{tab:pr_age}
\centering
\begin{tabular}{l cc}
\hline\hline
X & slope (dex Gyr$^{-1}$) & intercept (dex) \\
\hline
Sr & $\phantom{-}0.000\pm0.002$      & $-1.758\pm0.010$  \\
Y  & $\phantom{-}0.003\pm0.002$  & $-1.500\pm0.010$    \\
Zr & $-0.002\pm0.002$ & $-1.699\pm0.009$ \\
Ba & $\phantom{-}0.009\pm0.003$  & $-1.257\pm0.012$ \\
La & $\phantom{-}0.003\pm0.003$  & $-0.364\pm0.012$ \\
Ce & $\phantom{-}0.001\pm0.003$  & $-0.726\pm0.012$ \\
Pr & $-0.003\pm0.003$ & $-0.332\pm0.011$ \\
Nd & $\phantom{-}0.006\pm0.003$  & $-0.953\pm0.011$ \\
Sm & $\phantom{-}0.001\pm0.003$  & $-0.633\pm0.009$ \\
Eu & $\phantom{-}0.004\pm0.003$  & $-0.394\pm0.008$ \\
Gd & $-0.001\pm0.003$ & $-0.818\pm0.009$ \\
Dy & $\phantom{-}0.001\pm0.003$  & $-0.895\pm0.010$  \\
\hline
\end{tabular}
\end{table}

%% file: Tables/ThX_feh.tex
\begin{table*}[htbp!]
\caption{Slopes and intercepts from the ODR fits for $\log\epsilon$(Th/X$_r$)$_\text{ZAMS}$ with \fe. As in Tables \ref{tab:fr_feh} and \ref{tab:rabd_feh}, we report fits for the thin and thick-disk stars separately.}
\label{tab:pr_feh}
\centering
\begin{tabular}{l cc cc}
\hline\hline
X & \multicolumn{2}{c}{Thin disk} & \multicolumn{2}{c}{Thick disk} \\
    & slope & intercept (dex) & slope & intercept (dex) \\
\hline
Sr & $-0.29\pm0.08$ & $-1.756\pm0.005$ & $-0.33\pm0.17$ & $-1.67\pm0.02$ \\
Y  & $-0.29\pm0.08$ & $-1.488\pm0.005$ & $-0.41\pm0.09$ & $-1.382\pm0.008$ \\
Zr & $-0.08\pm0.09$ & $-1.704\pm0.006$ & $-0.23\pm0.21$ & $-1.64\pm0.02$ \\
Ba & $-0.11\pm0.11$ & $-1.224\pm0.007$ & $-0.43\pm0.12$ & $-1.16\pm0.01$ \\
La & $\phantom{-}0.22\pm0.11$  & $-0.356\pm0.007$ & $-0.26\pm0.31$ & $-0.32\pm0.03$  \\
Ce & $\phantom{-}0.21\pm0.10$   & $-0.726\pm0.007$ & $-0.25\pm0.14$ & $-0.69\pm0.01$ \\
Pr & $\phantom{-}0.27\pm0.10$   & $-0.344\pm0.007$ & $-0.40\pm0.25$  & $-0.32\pm0.02$ \\
Nd & $\phantom{-}0.15\pm0.11$  & $-0.935\pm0.007$ & $-0.25\pm0.17$ & $-0.86\pm0.02$ \\
Sm & $\phantom{-}0.00\pm0.09$     & $-0.630\pm0.006$  & $-0.30\pm0.20$   & $-0.58\pm0.02$ \\
Eu & $-0.11\pm0.11$ & $-0.386\pm0.006$ & $-0.39\pm0.08$ & $-0.302\pm0.007$ \\
Gd & $-0.16\pm0.11$ & $-0.818\pm0.007$ & $-0.24\pm0.21$ & $-0.77\pm0.02$ \\
Dy & $\phantom{-}0.03\pm0.10$   & $-0.892\pm0.007$ & $-0.32\pm0.24$ & $-0.83\pm0.02$ \\
\hline
\end{tabular}
\end{table*}